\documentclass[10pt,twocolumn]{article}
\usepackage[letterpaper,top=1.9cm,bottom=2.2cm,left=1.9cm,right=1.9cm,columnsep=0.6cm]{geometry}
\usepackage{newtxtext}
\usepackage{titlesec}
\usepackage[numbers,sort&compress]{natbib}
\usepackage[english]{babel}

\usepackage[utf8]{inputenc} 
\usepackage{amsmath}
\usepackage{amsfonts}
\usepackage{amssymb}
\usepackage{mathtools}
\usepackage{graphicx}
\usepackage{physics}
\usepackage{cancel}
\usepackage{tikz}
\usetikzlibrary{positioning,arrows.meta}
\usepackage{circuitikz}
\usetikzlibrary{fit}
\usetikzlibrary{positioning}
\usetikzlibrary{decorations.pathmorphing, decorations.pathreplacing, decorations.markings, backgrounds}
\usepackage{tikz-network}
\usepackage{makecell}
\usepackage[nohyperlinks, nolist]{acronym}
\usepackage{afterpage}
\usepackage{colortbl}
\usepackage{xcolor}
\usepackage{setspace}
\usepackage[version=4]{mhchem}

\usetikzlibrary{arrows.meta,positioning,shapes.geometric,calc}

\definecolor{swordblue}{RGB}{36,74,210}
\definecolor{lightblue}{RGB}{235,241,255}
\definecolor{softgray}{RGB}{246,246,246}
\definecolor{successgreen}{RGB}{225,246,231}
\definecolor{decisionyellow}{RGB}{255,247,214}

\tikzset{
  flowarrow/.style={
    -{Stealth[length=3.2mm,width=2.2mm]},
    line width=1.15pt,
    draw=swordblue,
    rounded corners=4pt
  },
  process/.style={
    rectangle,
    rounded corners=3pt,
    draw=swordblue,
    line width=1.15pt,
    fill=lightblue,
    text width=10.6cm,
    minimum height=1.35cm,
    align=center,
    inner sep=7pt,
    font=\large
  },
  state/.style={
    rectangle,
    rounded corners=3pt,
    draw=black!70,
    line width=1.15pt,
    fill=softgray,
    text width=10.6cm,
    minimum height=1.25cm,
    align=center,
    inner sep=7pt,
    font=\large
  },
  decision/.style={
    diamond,
    aspect=2.3,
    draw=black!75,
    line width=1.15pt,
    fill=decisionyellow,
    text width=5.4cm,
    align=center,
    inner sep=3pt,
    font=\large
  },
  terminal/.style={
    rectangle,
    rounded corners=6pt,
    draw=green!45!black,
    line width=1.3pt,
    fill=successgreen,
    minimum width=4.2cm,
    minimum height=1.15cm,
    align=center,
    font=\bfseries\Large
  },
  smalllabel/.style={
    fill=white,
    inner sep=2pt,
    font=\normalsize
  }
}

\graphicspath{{figures/}}
\makeatletter
\def\input@path{{figures/}}
\makeatother

\pgfdeclaredecoration{simple line}{start}
{
  \state{start}[width = +0pt,
                next state=step]{
    \pgfpathmoveto{\pgfpoint{0pt}{0pt}}
  }
  \state{step}[auto end on length    = 3pt,
               auto corner on length = 3pt,               
               width=+1pt]
  {
    \pgfpathlineto{\pgfpoint{1pt}{0pt}}
  }
  \state{final}
  {}
}

\makeatletter
\def\pgf@stroke@inner@line@if@needed{%
  \ifdim\pgfinnerlinewidth>0pt\relax%
    \let\pgf@temp@save=\pgf@strokecolor@global
    \pgfsys@beginscope%
    {%
      \pgfsetrectcap
      \pgfsys@setlinewidth{\pgfinnerlinewidth}%
      \pgfsetstrokecolor{\pgfinnerstrokecolor}%
      \pgfsyssoftpath@invokecurrentpath%
      \pgfsys@stroke%
    }%
    \pgfsys@endscope%
    \global\let\pgf@strokecolor@global=\pgf@temp@save
  \fi%
}

\makeatother
\usepackage[colorlinks=true,allcolors=blue]{hyperref}
\newif\ifrevtex \revtextrue

\renewcommand{\thefigure}{\arabic{figure}}

\newlength{\dch}
\newlength{\sch}

\newcommand{\vampyr}{\texttt{VAMPyR}}

\newcommand{\mrchem}{\texttt{MRChem}}
\newcommand{\mrcpp}{\texttt{MRCPP}}

\newcommand{\GATL}{\texttt{GATL}}

\usepackage{booktabs}
\usepackage{environ}
\usepackage{adjustbox}
\NewEnviron{eqfit}{\begin{equation}\adjustbox{max width=\dimexpr\linewidth-2.4em\relax,center}{$\displaystyle\BODY$}\end{equation}}
\usepackage{array}
\usepackage{longtable}

\usepackage{pgfplots}
\pgfplotsset{compat=1.18}
\usepgfplotslibrary{groupplots}
\definecolor{cfour}{HTML}{D55E00}
\definecolor{ctwoq}{HTML}{0072B2}
\definecolor{coneB}{HTML}{009E73}
\definecolor{coneH}{HTML}{CC79A7}
\definecolor{cgrowth}{gray}{0.88}
\pgfplotsset{
  mvbase/.style={font=\footnotesize, tick label style={font=\scriptsize}, label style={font=\footnotesize},
    legend style={font=\scriptsize, draw=none, fill=none}, axis line style={black!70}, tick style={black!70}},
  s4c/.style={color=cfour, mark=*, mark size=1.3pt, only marks},
  s2q/.style={color=ctwoq, mark=square*, mark size=1.2pt, only marks},
  s1B/.style={color=coneB, mark=triangle, mark size=2.0pt, only marks, mark options={line width=0.5pt}},
  s1H/.style={color=coneH, mark=diamond*, mark size=1.5pt, only marks},
}

\usetikzlibrary{arrows.meta}
\definecolor{covK}{HTML}{1F2041}
\definecolor{covJ}{HTML}{E3A21A}
\definecolor{covJedge}{HTML}{5B3F00}
\definecolor{covSlate}{HTML}{737F8C}
\definecolor{covPurple}{HTML}{762A83}
\definecolor{covGreen}{HTML}{1B7837}
\definecolor{covGrey}{HTML}{E6E6E6}

\pgfplotsset{
  colormap={covDensity}{rgb255(0cm)=(255,255,255) rgb255(1cm)=(238,240,243) rgb255(2cm)=(214,219,225) rgb255(3cm)=(184,192,201) rgb255(4cm)=(150,160,172) rgb255(5cm)=(115,127,140)},
  colormap={covDiv}{rgb255(0cm)=(64,0,75) rgb255(1cm)=(118,42,131) rgb255(2cm)=(153,112,171) rgb255(3cm)=(194,165,207) rgb255(4cm)=(231,212,232) rgb255(5cm)=(247,247,247) rgb255(6cm)=(217,240,211) rgb255(7cm)=(166,219,160) rgb255(8cm)=(90,174,97) rgb255(9cm)=(27,120,55) rgb255(10cm)=(0,68,27)},
  colormap={covCyc}{rgb255(0cm)=(45,45,45) rgb255(1cm)=(118,42,131) rgb255(2cm)=(153,112,171) rgb255(3cm)=(231,212,232) rgb255(4cm)=(247,247,247) rgb255(5cm)=(217,240,211) rgb255(6cm)=(90,174,97) rgb255(7cm)=(27,120,55) rgb255(8cm)=(45,45,45)},
  colormap={covSeq}{rgb255(0cm)=(68,1,84) rgb255(1cm)=(71,45,123) rgb255(2cm)=(59,82,139) rgb255(3cm)=(44,114,142) rgb255(4cm)=(33,145,140) rgb255(5cm)=(40,174,128) rgb255(6cm)=(94,201,98) rgb255(7cm)=(173,220,48) rgb255(8cm)=(253,231,37)},
  covmap/.style={mvbase, scale only axis, axis on top, enlargelimits=false, unbounded coords=jump,
    axis background/.style={fill=covGrey}},
  covline/.style={mvbase, scale only axis, enlargelimits=false, clip=true},
  covpanel/.style={mvbase},
}

\newcommand{\compfunc}{\texttt{CompFunction}}

\ifrevtex
  \newenvironment{widetable}[1][tb]{\begin{table*}[#1]}{\end{table*}}
  \newenvironment{widefigure}[1][tb]{\begin{figure*}[#1]}{\end{figure*}}
  \newcommand{\layoutwidth}{0.75\linewidth}
\else
  \newenvironment{widetable}[1][tb]{\begin{table}[#1]}{\end{table}}
  \newenvironment{widefigure}[1][tb]{\begin{figure}[#1]}{\end{figure}}
  \newcommand{\layoutwidth}{\linewidth}
\fi

\makeatletter
\renewcommand\thesection{\Roman{section}}
\renewcommand\thesubsection{\Alph{subsection}}
\titleformat{\section}{\centering\normalfont\small\scshape}{\thesection.}{0.6em}{}
\titleformat{\subsection}{\centering\normalfont\small\itshape}{\thesubsection.}{0.6em}{}
\titleformat{\subsubsection}{\normalfont\small\itshape}{\thesubsubsection.}{0.6em}{}
\titlespacing*{\section}{0pt}{1.6ex plus .5ex}{1.0ex}
\titlespacing*{\subsection}{0pt}{1.4ex plus .4ex}{0.8ex}
\newcommand\affiliation[1]{\gdef\@affil{#1}}
\newcommand\email[1]{\gdef\@emailaddr{#1}}
\newcommand\keywords[1]{}
\RenewEnviron{abstract}{\global\let\@abstracttext\BODY}
\renewcommand\maketitle{%
  \twocolumn[\begin{@twocolumnfalse}%
    \begin{center}{\Large\bfseries\@title\par}\vskip 1.2ex
    {\normalsize\@author\par}\vskip 0.6ex
    {\small\itshape\@affil\par}{\small\@emailaddr\par}\end{center}\vskip 0.8ex
    \begin{center}\begin{minipage}{0.88\textwidth}\small\@abstracttext\end{minipage}\end{center}\vskip 2ex
  \end{@twocolumnfalse}]}
\newenvironment{acknowledgments}{\section*{Acknowledgments}}{}
\makeatother
\title{The Cost of Equivalent Exchange Law: Complex, Hypercomplex and Dirac–Hestenes Spinors on Adaptive Multiwavelet Grids.}

\newcommand\orcid[1]{\,\href{https://orcid.org/#1}{\begingroup\setlength{\fboxsep}{0pt}\colorbox[HTML]{A6CE39}{\raisebox{0pt}[0.8em][0.15em]{\scriptsize\bfseries\color{white}\,iD\,}}\endgroup}}
\author{Jacopo Masotti\orcid{0009-0000-5240-2499}}
\email{jacopo.masotti@uit.no}
\affiliation{Hylleraas Centre, Department of Chemistry, UiT University of Troms\o{}, The Arctic University of Norway, N-9037 Troms\o{}, Norway}


\begin{document}

\begin{abstract}
A Dirac spinor has eight real degrees of freedom at each point in space, but how many adaptive grids do we need to represent it?
We extend the multiwavelet library \mrcpp{} to store an orbital as two quaternions, one biquaternion or one Dirac--Hestenes spinor and compare these representations with four complex trees in a standard \compfunc{}.
In Dirac--Coulomb calculations on one-, two- and four-electron systems, all three alternatives reproduced the reference energies within the requested relative tolerance wherever both calculations converged.
The single-tree representations were faster in 51 of 53 comparisons and used less peak memory in all 53, while the Dirac--Hestenes form also allowed us to trace a local reversal of the spin density in HgH$^{77+}$ to the geometry of the small component.
\end{abstract}

\maketitle

\section{Introduction}
Since Dirac introduced his relativistic wave equation for the electron in 1928, physicists and chemists have commonly represented the Dirac spinor by four complex components. This choice arose naturally from Dirac's search for a first-order wave equation consistent with the relativistic energy--momentum relation. In modern notation, the corresponding gamma matrices factorise the free Klein--Gordon operator and admit a minimal complex representation by \(4 \times 4\) matrices in four-dimensional spacetime~\cite{Dirac1928}.

Dirac's original formulation already accounted for electron spin~\cite{Dirac1928}. Its geometric interpretation was later made explicit by Hestenes, who showed how the same Dirac spinor could be represented by an even multivector in the real Clifford algebra of Minkowski spacetime~\cite{Hestenes1967}. The familiar column of four complex components is thus one of several ways to represent the same geometric object.

In algebraic terms, a Dirac spinor belongs to a space on which the Clifford algebra of Minkowski spacetime acts. This action determines how the spinor transforms under spatial rotations and Lorentz boosts, both of which are generated by rotors. To pass from one representation to another, one must specify an invertible map between the spinor spaces and carry the action of each operator through that map, making them isomorphic. The resulting representations then describe the same transformations in different mathematical forms.

This freedom allows for alternative and potentially more efficient formulations of the Dirac equation. Relativistic quantum chemistry already makes use of quaternion algebra to exploit time-reversal symmetry in atomic-orbital (AO) basis calculations~\cite{SaueJensen1999,DyallFaegri2007,SaueDIRAC2020}. Complex quaternions, also called biquaternions, have likewise been used in the resolution-of-the-identity treatment of the Coulomb term in relativistic electron dynamics~\cite{Konecny2018}. A further possibility is to work directly with the spinor as a multivector in spacetime algebra~\cite{Hestenes1967}.

Although these representations are mathematically equivalent when the corresponding operator actions are preserved, the choice of how to store and manipulate a spinor can matter in practical calculations. All four representations considered here carry eight real degrees of freedom at each point in space. How those degrees of freedom are grouped during adaptive refinement can, however, affect both runtime and memory use.

Four-component Dirac--Fock calculations have already been performed in an adaptive multiwavelet basis, which can refine locally where the orbitals vary rapidly, particularly near the nuclei~\cite{Anderson2019}. It is less clear \emph{a priori} how different groupings of the spinor components affect the cost of reaching a given precision in such a basis.

Let us consider, for instance, a component of an orbital which vanishes by symmetry. How much should it cost to represent zero? In exact arithmetic the answer is straightforward. In a numerical calculation, however, a component which is zero to within the precision of the orbital may still have a small, finite norm. If we ask for a given precision relative to the norm of this component alone, we may end up describing numerical noise in considerable detail.

In \mrcpp{}~\cite{MRCPP}, the natural starting point for a Dirac calculation is to use a single \compfunc{} with four independently adaptive complex trees. We extend the library to deal with multivector-valued functions and ask two questions. Do the alternative representations reproduce the results obtained with the standard complex functions? If so, what do we gain, if anything, by using them?

We address the first question by comparing the energies and convergence of the four formulations for simple atomic and molecular systems. For the second, we consider both the cost of the calculation and what we can learn from the converged spinor. In particular, by storing a Dirac--Hestenes spinor we have, at each regular point in space, a local spacetime frame. We shall see how the way in which this frame varies from point to point helps us understand the structure of a relativistic orbital.

\subsection{Dirac spinors}
To see where this freedom in the choice of representation comes from, it is useful to retrace the argument leading to the Dirac equation.

Let us consider a free particle of rest mass \(m\), whose energy and momentum are related through
\begin{equation}
    E^2 = c^2 \mathbf{p}^2 + m^2c^4.
\end{equation}
Introducing the four-momentum \(p^\mu = (E/c,\mathbf{p})\), the same relation can be expressed in a manifestly Lorentz-invariant form as
\begin{equation}
    p^\mu p_\mu = \eta^{\mu\nu}p_\mu p_\nu = m^2c^2,
\end{equation}
where \(\eta^{\mu\nu}=\operatorname{diag}(1,-1,-1,-1)\) denotes the metric of Minkowski spacetime. Upon identifying the momentum with the differential operator \(p_\mu \rightarrow i\hbar\partial_\mu\), with \(\partial_\mu = \partial/\partial x^\mu\) and \(x^\mu=(ct,\mathbf{x})\), one obtains the Klein--Gordon equation.

Dirac's intention was to arrive at a relativistic wave equation which, much like the Schr\"odinger equation, would be of first order in time. The symmetry between space and time required by Lorentz covariance suggested an equation which would also be of first order in the spatial derivatives. To this end, let us look for a set of algebraic objects \(\gamma^\mu\) such that the quadratic relation above might be factorised as
\begin{eqfit}
    (\gamma^\mu p_\mu-mc)
    (\gamma^\nu p_\nu+mc)
    =
    (p^\mu p_\mu-m^2c^2)\mathbf{1},
\end{eqfit}
where \(\mathbf{1}\) denotes the identity element of the algebra.

Since the components of the momentum commute with one another, the requirement that this equality holds for arbitrary momenta reduces to
\begin{equation}
    \frac{1}{2}
    \left(\gamma^\mu\gamma^\nu+
          \gamma^\nu\gamma^\mu\right)
    =\eta^{\mu\nu}\mathbf{1}.
    \label{eq:clifford_relation}
\end{equation}
The geometrical significance of this relation becomes apparent upon inspection of its diagonal and off-diagonal elements. The former prescribe the square of each generator according to the signature of spacetime, while the latter prescribe the anticommutation of mutually orthogonal generators. These are precisely the defining relations of the real Clifford algebra \(\mathrm{Cl}(1,3)\), generated over Minkowski spacetime~\cite{Hestenes1967}.

The corresponding first-order wave equation can then be written as
\begin{equation}
    \left(i\hbar\gamma^\mu\partial_\mu-mc\right)
    \psi(x)=0,
    \label{eq:dirac_equation}
\end{equation}
provided that the wavefunction \(\psi(x)\) belongs to a space upon which the generators \(\gamma^\mu\) can act.

It is interesting to observe how the requirements imposed on the equation have, in turn, imposed constraints on the very nature of the wavefunction. The latter must transform under Lorentz transformations in a manner compatible with the algebraic action of the generators. In particular, the Dirac spinor transforms according to a representation of the spin group \(\mathrm{Spin}^{+}(1,3)\), the double cover of the proper orthochronous Lorentz group. As a consequence, a full spatial rotation of \(2\pi\) changes the sign of the spinor, while a rotation of \(4\pi\) restores its original value. It is through these transformation properties that the spinorial nature of the electron enters the theory.

In the context of Dirac theory, a spinor wavefunction may thus be regarded as a field which associates to each point in spacetime an element of a Dirac spinor space or, in more abstract terms, as a section of a spinor bundle~\cite{LawsonMichelsohn1989}. The base space is then Minkowski spacetime \(\mathbb{R}^{1,3}\), while the fibre is the space of Dirac spinors upon which the Clifford algebra acts. In the context of time-independent relativistic quantum chemistry, it is sufficient to consider the restriction of this bundle to a spatial hypersurface, reducing the base space to \(\mathbb{R}^3\) while retaining the full Dirac spinor space as its fibre. In the usual complex formulation, this space is an irreducible module of the complexified spacetime Clifford algebra and comprises eight real degrees of freedom. Its elements are characterised by the way in which the algebra acts upon them and, consequently, by their behaviour under spacetime transformations.

It is worth emphasising that, up to this point, the algebraic relations have prescribed the mathematical structure of the spinor and the action of the operators upon it, leaving considerable freedom as to how these are to be represented. This distinction between the underlying algebraic structure and the numerical objects chosen to realise it~\cite{Pauli1936,Hestenes1967} forms the starting point of the present work.

\subsection{Geometric algebra}

The Clifford algebra appeared quite naturally in the derivation of the Dirac equation as a consequence of the algebraic constraints imposed on the $\gamma^\mu$ matrices. One can, however, construct such an algebra starting from the geometry of the space itself, without resorting to any matrix representation. This is the idea behind geometric algebra~\cite{FrancisKosowsky2005}.

Given an $n$-dimensional real vector space equipped with a metric of signature $(p,q)$, with $n=p+q$, one can construct the associated Clifford algebra, $\mathrm{Cl}(p,q)$, by introducing an associative product between vectors, referred to as the geometric product. Given two vectors $a$ and $b$, their geometric product can be decomposed into a symmetric and an antisymmetric part,
\begin{eqfit}
    ab=\underbrace{\frac{1}{2}(ab+ba)}_{a\cdot b}
       +\underbrace{\frac{1}{2}(ab-ba)}_{a\wedge b}.
    \label{eq:ga_geometric_product}
\end{eqfit}
While the former is the scalar product, encoding the metric of the space, the latter is the exterior product, which, when non-zero, represents the oriented plane element spanned by the two vectors. Such an object is referred to as a bivector. Given an orthonormal basis $\{g_i\}$, the geometric product is therefore governed by
\begin{equation}
    g_i g_j+g_j g_i=2\eta_{ij},
    \label{eq:ga_clifford_relation}
\end{equation}
where $\eta_{ij}$ are the components of the metric, with $p$ positive and $q$ negative diagonal entries. It is interesting to note that for two orthogonal unit vectors of the same signature, $(g_i g_j)^2=-g_i^2g_j^2=-1$. Thus, quantities whose square is negative arise naturally from the geometry of the space. By taking products of distinct basis vectors, one obtains a basis for the algebra consisting of $2^n$ elements, ranging from scalars (grade zero) to the pseudoscalar (grade $n$). A linear combination of such elements is referred to as a multivector. Of particular interest is the even subalgebra, $\mathrm{Cl}^{+}(p,q)$, consisting of multivectors of even grades and itself closed under the geometric product.

Once this is taken into consideration, it is quite natural to see how the algebraic constraints imposed on the $\gamma^\mu$ matrices in the Dirac factorisation of the Klein--Gordon operator, given in \eqref{eq:clifford_relation}, amount to the defining relation of the Clifford algebra associated with Minkowski spacetime, $\mathrm{Cl}(1,3)$. Since Dirac spinors are conventionally defined over the complex numbers and the operators acting on them are complex-linear, the Dirac algebra is often taken to be the complexified spacetime algebra, $\mathbb{C}\otimes_{\mathbb{R}}\mathrm{Cl}(1,3)$.

\paragraph{Rotors}
Another interesting aspect of the algebra becomes apparent when looking at rotations. In fact, instead of specifying an axis of rotation, one can specify the plane in which the rotation takes place in terms of a unit bivector $B$ formed from two orthonormal vectors spanning that plane, with $B^2=-1$ for a spatial rotation. A rotation by an angle $\theta$ can then be represented by the even multivector
\begin{equation}
    R=\exp\left(-\frac{\theta}{2}B\right)
    =\cos\frac{\theta}{2}-B\sin\frac{\theta}{2},
    \label{eq:ga_rotor}
\end{equation}
referred to as a rotor. Its action on a vector $a$ is given by
\begin{equation}
    a'=Ra\widetilde{R},
    \qquad R\widetilde{R}=1,
    \label{eq:ga_rotor_action}
\end{equation}
where the tilde denotes reversion, i.e., the operation of reversing the order of the vectors in a geometric product. Spinors, on the other hand, transform by the one-sided action $s'=Rs$. It is thus rather natural to see why a rotation by $2\pi$, for which $R=-1$, leaves a vector unchanged but changes the sign of a spinor~\cite{FrancisKosowsky2005}.

\paragraph{Minimal left ideals}
A way of understanding where spinors sit within the algebra itself is through the notion of a minimal left ideal. Given an algebra $\mathcal{A}$, a left ideal is a linear subspace which is closed under left multiplication by any element of $\mathcal{A}$. It is minimal if it is non-zero and contains no proper non-zero left ideal. In the Clifford algebras of interest here, such a space can be constructed as~\cite{Floerchinger2021}
\begin{equation}
    \mathcal{S}=\mathcal{A}f
    =\{Af\mid A\in\mathcal{A}\},
    \qquad f^2=f,
    \label{eq:ga_minimal_left_ideal}
\end{equation}
where $f$ is a primitive idempotent, i.e., a non-zero idempotent which cannot be decomposed into the sum of two non-zero, mutually annihilating idempotents. For instance, in the complexified spacetime algebra
$\mathcal{A}=\mathbb{C}\otimes_{\mathbb{R}}\mathrm{Cl}(1,3)
\cong\mathcal{M}(4,\mathbb{C})$, choosing $f$ to correspond to the matrix $\operatorname{diag}(1,0,0,0)$ means that $Af$ retains only the first column of $A$, setting all the other columns to zero. Such an ideal thus accounts for the same four complex degrees of freedom as an ordinary Dirac spinor.

\paragraph{Spinor definition}
In this algebraic picture, a spinor is thus an element of a minimal left ideal, undergoing a one-sided transformation when acted upon by rotors. Note that this definition is rather abstract and does not require us to specify the explicit form of $f$ or the objects used to represent the algebra. For this reason, one could think of the spinor space as the smallest non-zero subspace of the algebra which is invariant under the left action of the whole algebra, and thus is closed.

\paragraph{Isomorphism}
In this context, it is interesting to note the following algebraic isomorphisms,
\begin{equation}
    \begin{gathered}
    \mathrm{Cl}^{+}(3,0)\cong\mathbb{H},\\
    \mathrm{Cl}^{+}(1,3)\cong\mathrm{Cl}(3,0)
    \cong\mathbb{H}_{\mathbb{C}},
    \end{gathered}
    \label{eq:ga_spinor_isomorphisms}
\end{equation}
where $\mathbb{H}$ and $\mathbb{H}_{\mathbb{C}}$ denote the quaternionic and biquaternionic algebras, respectively. The connection between the algebra of physical space and the Dirac equation has also been explored in the context of the relativistic Coulomb problem~\cite{RitchieWeatherford2012}. Rather than working explicitly with a left ideal of the complexified spacetime algebra, one can represent a Dirac spinor as an even multivector of the real spacetime algebra~\cite{Hestenes1967,FrancisKosowsky2005}, by identifying an appropriate complex structure within it. Such a multivector has $1+6+1=8$ real coefficients (a scalar, six bivector coefficients and a pseudoscalar coefficient), enough to account for all the degrees of freedom of the original spinor, as will be discussed in the following sections.

\paragraph{Endomorphisms and inner products}
An important point is that, since the spinors need to ``feel'' the action of the whole Clifford algebra they are generated from, the embedding must also account for the action of the algebra on the spinor space. In other words, it is not enough to find an algebra with eight real dimensions in which to represent a Dirac spinor; one also needs to map the action of the original Clifford algebra onto endomorphisms. For instance, in the even multivector representation of a Dirac spinor, the action of a spacetime vector cannot be represented by left multiplication by that vector alone, as the resulting multivector would be odd.

This becomes particularly important when dealing with quantum chemistry, where the inner product should be independent of the representation. For example, when computing the overlap, which is needed to orthonormalise a set of spinor functions, one needs to ensure that the inner product in the chosen representation returns the same complex number as in the original one. But how can we identify the appropriate quantity within the algebra?

To do so, we turn to the structure of the Clifford algebra itself and, more specifically, to the inner product of two spinors. Writing the spinors as two multivectors, $\Psi$ and $\Phi$, multiplied from the right by a primitive idempotent $f$, one can construct an algebra-valued inner product of the form
\begin{equation}
    (\Psi f)^\dagger(\Phi f)
    =f\Psi^\dagger\Phi f
    \in f\mathcal{A}f,
    \label{eq:ga_ideal_inner_product}
\end{equation}
where $f$ is chosen to be Hermitian, as in the example above, and $\dagger$ denotes the involution corresponding to Hermitian conjugation in the matrix representation. Note that reversion alone is not, in general, sufficient to recover the Hermitian inner product of Dirac spinors.

For a primitive idempotent of a non-degenerate real or complexified Clifford algebra, Schur's lemma implies that $f\mathcal{A}f$ is a division algebra, since right multiplication by its elements gives endomorphisms of the minimal left ideal commuting with the left action of $\mathcal{A}$. Being a finite-dimensional associative division algebra over $\mathbb{R}$, it must, by Frobenius' theorem, be isomorphic to $\mathbb{R}$, $\mathbb{C}$ or $\mathbb{H}$~\cite{Floerchinger2021}. In the case of the real spacetime algebra $\mathrm{Cl}(1,3)\cong\mathcal{M}(2,\mathbb{H})$, this division algebra is isomorphic to $\mathbb{H}$, whereas in its complexification, $\mathbb{C}\otimes_{\mathbb{R}}\mathrm{Cl}(1,3)\cong\mathcal{M}(4,\mathbb{C})$, it is isomorphic to $\mathbb{C}$. This can be readily understood from the matrix example above, in which $f\Psi^\dagger\Phi f$ retains only the first diagonal entry of $\Psi^\dagger\Phi$, i.e., the ordinary Hermitian inner product of the two corresponding column spinors, multiplied by $f$.

Thus, as we shall see in the upcoming sections, when working with alternative representations, care must be taken to define the inner product between spinors so that it recovers both the real and imaginary parts of the original complex Hermitian inner product, and not merely its real part or the norm of a spinor.

\section{Four Representations of a Dirac Orbital}
\subsection{Complex}
When Dirac originally formulated his relativistic wave equation, he needed to find mathematical objects capable of satisfying the relations imposed by \eqref{eq:clifford_relation}. Given the non-commutative nature of these objects, he naturally turned to matrix algebra, employing matrices with complex entries within the usual framework of quantum mechanics~\cite{Dirac1928}.

By that point, Pauli had already achieved something similar by introducing spin into non-relativistic quantum mechanics through the three Pauli matrices, which are $2\times 2$ complex matrices $\sigma_k \in \mathcal{M}(2,\mathbb{C})$~\cite{Pauli1927}. For \eqref{eq:clifford_relation} to be satisfied, however, the smallest admissible complex matrix representation is four-dimensional. In what is known today as the standard Dirac representation, the matrices $\gamma^\mu \in \mathcal{M}(4,\mathbb{C})$ take the form
\begin{equation}\label{eq:dirac_representation}
    \gamma^0 =
    \begin{pmatrix}
        \mathbb{I}_2 & 0\\
        0 & -\mathbb{I}_2
    \end{pmatrix},
    \quad
    \gamma^k =
    \begin{pmatrix}
        0 & \sigma^k\\
        -\sigma^k & 0
    \end{pmatrix},
\end{equation}
where $\mathbb{I}_2$ is the $2\times 2$ identity matrix and $k=1,2,3$.

Within this representation, mathematical consistency requires the solution of \eqref{eq:dirac_equation} to be $\Psi(x) \in \mathbb{C}^4$. The Dirac spinor represented in this way can be interpreted as the direct sum of two two-component spinors, conventionally referred to as the large and small components, reflecting their relative magnitude for positive-energy electronic states in the non-relativistic regime. Introducing $\alpha^k=\gamma^0\gamma^k$ and $\beta=\gamma^0$, the Dirac Hamiltonian in the presence of an electrostatic potential $\hat{V}$ can be written as
\begin{equation}\label{eq:dirac_hamiltonian}
    \begin{gathered}
    \hat{H}_D = c(\vec{\alpha}\cdot\hat{\vec{p}})
    + \beta mc^2 + \hat{V}\\
    =
    \begin{pmatrix}
        (mc^2+\hat{V})\mathbb{I}_2 &
        c(\vec{\sigma}\cdot\hat{\vec{p}})\\
        c(\vec{\sigma}\cdot\hat{\vec{p}}) &
        (-mc^2+\hat{V})\mathbb{I}_2
    \end{pmatrix},\\
    \Psi(x) =
    \begin{pmatrix}
        \psi_L(x)\\
        \psi_S(x)
    \end{pmatrix}.
    \end{gathered}
\end{equation}
The distinction between the large and small components follows naturally from the diagonal form of the rest mass term in this representation. In the non-relativistic limit, $c\to\infty$, the small component of a positive-energy electronic state vanishes relative to the large component. Upon subtracting the rest mass energy, the equation for the latter reduces to the Pauli equation, or to the Schr\"odinger equation for each spin component in the absence of magnetic fields.

Since $\gamma^\mu \in \mathcal{M}(4,\mathbb{C})$, the relativistic electronic Hamiltonian in this representation takes the form of a complex matrix-valued operator. Dirac's representation of the $\gamma^\mu$ matrices is one of infinitely many possible choices and, as it turns out, there is already considerable freedom at this level. In fact, any set of $4\times 4$ complex matrices satisfying \eqref{eq:clifford_relation} provides a faithful representation of the complexified spacetime Clifford algebra~\cite{Pauli1936}. While the resulting Hamiltonian and the components of its solution $\Psi(x)$ will generally differ, the underlying physical objects they represent remain the same, provided that all operators and states are transformed consistently.

Although mathematically equivalent, different representations may give rise to differently structured systems of differential equations. The choice of representation can thus be exploited to simplify particular algebraic operations or to obtain a numerical advantage in the solution of the Dirac equation, as recently demonstrated within a multiwavelet framework~\cite{Masotti2026SWORD}.

\subsection{Quaternionic representation}\label{sec:Quaternionic}

In general, a Dirac spinor can always be decomposed into two two-component spinors, a top one $T$ and a bottom one $B$, which, in the chiral representation, correspond to the two Weyl components. In the standard Dirac representation the same two blocks correspond to the large and small components. This also gives the Hamiltonian a block structure
\begin{equation}
    \hat H \Psi(x) = \begin{pmatrix}
        \hat H_{TT} & \hat H_{TB}\\
        \hat H_{BT} & \hat H_{BB}
    \end{pmatrix}
    \begin{pmatrix}
        \psi_T(x)\\
        \psi_B(x)
    \end{pmatrix}.
\end{equation}
Each block acts on a two-component complex spinor and can therefore be expanded in terms of the identity and the Pauli matrices. Looking at the matrices $-I\sigma_k$, where $I$ denotes the complex imaginary unit, one can notice how their multiplication rules are precisely those of the quaternionic imaginary units. In fact, given the isomorphism
\begin{equation}
    \begin{aligned}
        \mathbb I_2 &\longleftrightarrow 1,\\
        -I\sigma_x &\longleftrightarrow \mathbf i,\\
        -I\sigma_y &\longleftrightarrow \mathbf j,\\
        -I\sigma_z &\longleftrightarrow \mathbf k,
    \end{aligned}
\end{equation}
it follows that the real algebra spanned by these four matrices is isomorphic to the quaternion algebra $\mathbb H$.

Each of these two-component spinors is characterised by four real degrees of freedom, which is also the number of real degrees of freedom needed to define a quaternion. We can thus introduce an embedding of the two-component complex spinor into the quaternion algebra \cite{DeLeo2001},
\begin{equation}
    \begin{pmatrix}
        z_\alpha\\
        z_\beta
    \end{pmatrix}
    \longmapsto q = z_\alpha+\mathbf j z_\beta,
\end{equation}
where the complex numbers $z_\alpha$ and $z_\beta$ are embedded in the quaternionic subalgebra spanned by $\{1,\mathbf k\}$, identifying $I$ with $-\mathbf k$. More explicitly, if $z_s=a_s+Ib_s$, with $a_s,b_s\in\mathbb R$, the corresponding quaternion reads
\begin{equation}
    q = a_\alpha-b_\beta\mathbf i
        +a_\beta\mathbf j-b_\alpha\mathbf k.
\end{equation}

One has to be careful, however, when translating the action of a complex scalar onto the quaternionic spinor, as quaternionic multiplication is, in general, non-commutative. With the embedding defined above, while the action of $-I\sigma_k$ corresponds to a left multiplication by the associated quaternionic imaginary unit $\mathbf e_k$, the action of the complex imaginary unit $I$ corresponds to a right multiplication by $-\mathbf k$,
\begin{equation}
    \begin{aligned}
        -I\sigma_k\psi &\longleftrightarrow \mathbf e_k q,\\
        I\psi &\longleftrightarrow -q\mathbf k,\\
        \sigma_k\psi &\longleftrightarrow -\mathbf e_k q\mathbf k.
    \end{aligned}
\end{equation}
The Dirac spinor can consequently be represented in terms of two quaternion-valued functions
\begin{equation}
    \Psi(x)\longmapsto
    \begin{pmatrix}
        q_T(x)\\
        q_B(x)
    \end{pmatrix},
    \qquad q_T,q_B\in\mathbb H.
\end{equation}

Within the quaternion algebra, conjugation corresponds to a change of sign of all three imaginary components, i.e., given a quaternion
$$
    q=q_0+q_x\mathbf i+q_y\mathbf j+q_z\mathbf k,
$$
its conjugate is defined as
$$
    \overline q=q_0-q_x\mathbf i-q_y\mathbf j-q_z\mathbf k,
$$
so that the product of a quaternion with its conjugate gives its squared norm
\begin{equation}
    \overline q q =
    q_0^2+q_x^2+q_y^2+q_z^2.
\end{equation}

While this allows us to recover the norm of the original complex spinor, the product $\overline q_a q_b$ between two different spinors is, in general, quaternion-valued. In order to recover the original complex-valued inner product in the spinorial fibre, one has to project this product onto the subalgebra spanned by $\{1,\mathbf k\}$. Such a projection can be defined as
\begin{equation}
    \mathcal P_{\mathbb C}(q)=
    \frac{1}{2}(q-\mathbf k q\mathbf k).
\end{equation}
The inner product in the spinorial fibre can thus be recovered as
\begin{equation}
    \begin{split}
    \Psi_a^\dagger(x)\Psi_b(x)
    ={}&\mathcal P_{\mathbb C}\bigl(
        \overline q_{a,T}(x)q_{b,T}(x)\\
        &\qquad+\overline q_{a,B}(x)q_{b,B}(x)
    \bigr),
    \end{split}
\end{equation}
where the imaginary component along $-\mathbf k$ is identified with the complex imaginary unit $I$. The $L^2$ inner product is consequently given by
\begin{equation}
    \begin{split}
    \langle\Psi_a|\Psi_b\rangle ={}&
    \int_{\mathbb R^3}
    \mathcal P_{\mathbb C}\bigl(
        \overline q_{a,T}(x)q_{b,T}(x)\\
        &\qquad+\overline q_{a,B}(x)q_{b,B}(x)
    \bigr)\mathrm d^3x.
    \end{split}
\end{equation}

Looking at the one-electron Dirac Hamiltonian in the Dirac representation, in the presence of a real scalar potential $V(x)$ in Eq.~\eqref{eq:dirac_hamiltonian}, one can notice how, given $\hat{\mathbf p}=-I\nabla$ in atomic units, the kinetic term can be expressed purely in terms of the quaternionic imaginary units,
\begin{equation}
    \begin{split}
    \boldsymbol{\sigma}\cdot\hat{\mathbf p}
    &=-I\sum_{k=x,y,z}\sigma_k\partial_k\\
    &\longleftrightarrow
    \sum_{k=x,y,z}\mathbf e_k\partial_k.
    \end{split}
\end{equation}
We can thus introduce a quaternionic differential operator
\begin{equation}
    \nabla_{\mathbb H} =
    \mathbf i\partial_x+
    \mathbf j\partial_y+
    \mathbf k\partial_z,
\end{equation}
in terms of which the Dirac Hamiltonian can be written as
\begin{equation}
    \hat H_D^{\mathbb H} =
    \begin{pmatrix}
        V+mc^2 & c\nabla_{\mathbb H}\\
        c\nabla_{\mathbb H} & V-mc^2
    \end{pmatrix}.
\end{equation}
The action of the Hamiltonian on the spinor can therefore be expressed entirely in terms of left quaternionic multiplications and spatial derivatives, with the coupling between the complex spinorial components now being naturally accounted for by the multiplication rules of the quaternion algebra.

Another interesting aspect of such a representation becomes apparent when looking at the time-reversal symmetry of the spinor. In fact, the action of the time-reversal operator $\hat{\mathcal T}=-I\sigma_y\mathcal K$, where $\mathcal K$ denotes complex conjugation, corresponds to a simple right multiplication by the quaternionic imaginary unit $\mathbf j$,
\begin{equation}
    \hat{\mathcal T}\psi\longleftrightarrow q\mathbf j.
\end{equation}
The fact that applying the time-reversal operator twice gives back the negative of the original spinor is thus naturally accounted for by the algebra itself, as $\mathbf j^2=-1$.

\subsection{Biquaternions}
The idea behind the quaternionic representation can be pushed further by asking whether, instead of having two independent quaternions, one could represent the full Dirac spinor as a single element of an algebra. To do so, we can complexify the quaternionic algebra, giving rise to what are referred to as biquaternions (or complex quaternions). The use of such objects in the formulation of the Dirac equation can be traced back to the work of Lanczos~\cite{Lanczos1929}, and has also been explored more recently in the context of quaternionic analysis~\cite{Bolik2026}.

The biquaternionic algebra is obtained by allowing the coefficients of a quaternion to take values in $\mathbb{C}$, i.e.,
\begin{equation}
    \mathbb{H}_{\mathbb{C}}
    =
    \mathbb{C}\otimes_{\mathbb{R}}\mathbb{H}
    \cong \mathcal{M}(2,\mathbb{C}).
    \label{eq:biquaternion_algebra}
\end{equation}
An element $X\in\mathbb{H}_{\mathbb{C}}$ can thus be written as
\begin{equation}
    X(x)=q_R(x)+Iq_I(x),
    \qquad
    q_R,q_I\in\mathbb{H},
    \label{eq:biquaternion_decomposition}
\end{equation}
where $I$ is the ordinary complex imaginary unit, such that $I^2=-1$ and $I\mathbf{e}_k=\mathbf{e}_kI$. Each element of the algebra therefore accounts for eight real degrees of freedom, as required to describe a Dirac spinor. One should note that, unlike in the real quaternionic representation, the complex imaginary unit is now an element of the centre of the algebra.

The way in which the two quaternions are embedded into a single biquaternion can be understood by looking back at the matrix representation of the quaternionic units, $\mathbf{e}_k\leftrightarrow-I\sigma_k$. In the real quaternionic case, the first column of the matrix accounts for all the degrees of freedom of the two-component spinor, while the second column is fully determined by the first. By complexifying the algebra, the two columns become independent, allowing us to accommodate both the top and bottom components of the Dirac spinor in the same matrix,
\begin{equation}
    \begin{split}
    \Psi(x)&=
    \begin{pmatrix}
        \psi_T(x)\\
        \psi_B(x)
    \end{pmatrix}\\
    &\longleftrightarrow
    X(x)\longleftrightarrow
    \sqrt{2}
    \begin{pmatrix}
        \psi_T(x)&\psi_B(x)
    \end{pmatrix},
    \end{split}
    \label{eq:biquaternion_matrix_embedding}
\end{equation}
where the matrix on the right is the $2\times 2$ complex matrix formed by placing the two spinors next to one another. The factor $\sqrt{2}$ is introduced for the Euclidean norm of the biquaternionic coefficients to coincide with that of the original spinor.

Such an embedding can also be obtained directly from $q_T$ and $q_B$, by introducing the two projectors
\begin{equation}
    P_\pm=\frac{1}{2}(1\pm I\mathbf{k})
    \longleftrightarrow
    \frac{1}{2}(\mathbf{1}_2\pm\sigma_z).
    \label{eq:biquaternion_projectors}
\end{equation}
Right multiplication by $P_+$ allows us to retain only the first column of the matrix representing $q_T$. Similarly, since right multiplication by $-\mathbf{j}$ brings the first column of $q_B$ into the second column, the embedding reads
\begin{align}
    X(x)
    &=\sqrt{2}\left(q_T(x)P_+-q_B(x)\mathbf{j}P_-\right)
    \nonumber\\
    &=\frac{1}{\sqrt{2}}\Bigl[
        q_T(x)-q_B(x)\mathbf{j}
        \nonumber\\
    &\qquad+I\left(q_T(x)\mathbf{k}+q_B(x)\mathbf{i}\right)
    \Bigr].
    \label{eq:biquaternion_packing}
\end{align}
This also makes it apparent that the real and imaginary quaternionic parts of $X$ need not coincide with the original top and bottom quaternions. In fact, their combination is chosen so that the action of $I$ on the original spinor corresponds to the ordinary multiplication of $X$ by $I$.

Having defined the embedding, one can derive the form of the Hamiltonian by looking at how its different terms act on the two columns in \eqref{eq:biquaternion_matrix_embedding}. In the Dirac representation, the action of $\beta$ is that of changing the sign of the bottom component of the spinor, while the action of $\alpha_k$ is that of applying $\sigma_k$ to each component and exchanging the top and bottom ones. The former can be achieved by right multiplication by $\sigma_z$, while the latter can be achieved by left multiplication by $\sigma_k$ followed by right multiplication by $\sigma_x$. Making use of the quaternionic embedding of these matrices, we obtain
\begin{align}
    \beta\Psi
    &\longleftrightarrow IX\mathbf{k},
    \nonumber\\
    \alpha_k\Psi
    &\longleftrightarrow
    (I\mathbf{e}_k)X(I\mathbf{i})
    =-\mathbf{e}_kX\mathbf{i}.
    \label{eq:biquaternion_dirac_endomorphisms}
\end{align}
Note how the $\beta$ action is a direct consequence of $I P_{\pm}\mathbf{k} = \pm P_{\pm}$, while for the $\alpha$ action we have chosen the $\mathbf{i}$, as using $\mathbf{j}$ would have introduced an extra phase.

For a scalar electrostatic potential $V(x)$, the Dirac Hamiltonian in the biquaternionic representation then reads
\begin{equation}
    \begin{split}
    \hat{H}_D^{\mathbb{H}_{\mathbb{C}}}X(x)
    ={}&V(x)X(x)
    +Imc^2X(x)\mathbf{k}\\
    &+Ic\left(\nabla_{\mathbb{H}}X(x)\right)\mathbf{i},
    \end{split}
    \label{eq:biquaternion_dirac_hamiltonian}
\end{equation}
where $\nabla_{\mathbb{H}}$ is the same quaternionic differential operator as in the two-quaternion representation, acting from the left. Thus, what was previously accounted for by the block structure of the Hamiltonian is now accounted for by the left and right action of elements of the algebra on the spinor.

The scalar product of two Dirac spinors is also readily recovered in this representation. Denoting by $X$ and $Y$ the biquaternions corresponding to $\Psi$ and $\Phi$, respectively, we have
\begin{equation}
    \Psi^\dagger(x)\Phi(x)
    =
    \operatorname{Sc}\left(X^\ddagger(x)Y(x)\right),
    \label{eq:biquaternion_scalar_product}
\end{equation}
where $\operatorname{Sc}$ denotes the scalar coefficient of a biquaternion (which may be complex), and the $\ddagger$ consists of both quaternionic and complex conjugation ($q^\ddagger =\overline{q}^*$). In particular, the scalar coefficient of $X^\ddagger X$ gives the sum of the squares of its eight real coefficients.

Lastly, much like in the quaternionic representation, the action of the time-reversal operator $\hat{\mathcal{T}}$ on the biquaternion can be written rather simply as
\begin{equation}
    \hat{\mathcal{T}}X(x)=X^*(x)\mathbf{j},
    \qquad
    X^*=q_R-Iq_I,
    \label{eq:biquaternion_time_reversal}
\end{equation}
where $*$ denotes complex conjugation of the biquaternionic coefficients alone, leaving the quaternionic imaginary units unchanged. Indeed, this is equivalent to the right multiplication of both $q_T$ and $q_B$ by $\mathbf{j}$ prior to their embedding into $X$. Both the anti-linearity of the operator and the relation $\hat{\mathcal{T}}^2=-1$ are thus preserved.

\subsection{Hestenes spinors}
In general, within the algebraic formulation of spinors, a Dirac spinor can be described as an element of a minimal left ideal. For the complexified spacetime algebra, a suitable choice of primitive idempotent is~\cite{Rodrigues2004}
\begin{equation}\label{eq:primitive_idempotent}
    f=\frac{1}{4}(1+\gamma^0)(1+I\gamma^{12}),
\end{equation}
where $I$ denotes the ordinary complex imaginary unit, as in the previous sections, and $\gamma^{\mu\nu}=\gamma^\mu\gamma^\nu$ for distinct indices. The metric is $\eta=\operatorname{diag}(1,-1,-1,-1)$. This idempotent is the product of two commuting projectors. In the Dirac representation, the first projects onto the upper two components, i.e., the positive eigenspace of $\gamma^0$, while the second projects onto the spin-up eigenspace along the third spatial axis. Their product corresponds to $\operatorname{diag}(1,0,0,0)$ in $\mathcal{M}(4,\mathbb{C})$ representations. The former corresponds to the positive-energy branch of the free Dirac Hamiltonian at rest, but not in general. This choice fixes a reference ideal and does not restrict the energy or spin of the resulting spinor. Each successive right projection halves the dimension of the space. The real spacetime algebra has $\dim_{\mathbb{R}}\mathrm{Cl}_{\mathbb{R}}(1,3)=2^{1+3}=16$, which is doubled upon complexification, yielding 32 real dimensions. Thus, the minimal left ideal generated by $f$ has eight real dimensions.

Hestenes showed how to map the spinorial degrees of freedom of the complexified spacetime algebra $\mathrm{Cl}_{\mathbb{C}}(1,3)$ onto the even subalgebra of the real spacetime algebra, which is isomorphic to the real Clifford algebra of three-dimensional Euclidean space, $\mathrm{Cl}_{\mathbb{R}}^+(1,3)\cong\mathrm{Cl}_{\mathbb{R}}(3,0)$. In this way, it is possible to recast the complex four-component Dirac equation as an equation for a single real multivector~\cite{Hestenes1967,Hestenes1975}.

As already mentioned in the previous sections, it is not enough to find an algebra with the same number of degrees of freedom as the spinor space. It is also important to find a proper mapping for the action of the entire Clifford algebra on it. In practice, this is achieved by mapping the original operators onto real-linear endomorphisms of the target algebra, $\operatorname{End}_{\mathbb{R}}(\mathrm{Cl}_{\mathbb{R}}^+(1,3))$, preserving the complex structure of the original spinor space.

\paragraph{Quantum mechanics without complex numbers}
According to Hestenes, the role of complex numbers in Dirac theory can be understood in terms of geometrical operations, much in the same way that multiplication by $I$ rotates a complex number by $\pi/2$ in the complex plane~\cite{Hestenes1975}. We can thus study the effect of multiplication by the complex unit $I$ on a Dirac spinor to see which geometrical operation it induces, and then reproduce it as an endomorphism of the target algebra.

For example, taking $\Psi$ to be the algebraic spinor obtained by multiplying a multivector $\psi\in\mathrm{Cl}_{\mathbb{C}}(1,3)$ by the primitive idempotent $f$ from the right,
\begin{align*}
    I\Psi
    &= I\psi f\\
    &= \frac{1}{4}\psi(1+\gamma^0)(I-\gamma^{12})\\
    &= \frac{1}{4}\psi(1+\gamma^0)\gamma^{21}
       (1+I\gamma^{12})\\
    &= \psi\gamma^{21}f,
\end{align*}
where we have used $(\gamma^{12})^2=-1$ and the fact that $\gamma^{21}=-\gamma^{12}$ commutes with $\gamma^0$. From this we can see that
\begin{equation}
    \boxed{I\Psi=(\psi\gamma^{21})f.}
    \label{eq:hestenes_complex_action}
\end{equation}
Thus, the action of the ordinary complex imaginary unit can be reproduced by right multiplication of the representative multivector by a real spatial bivector, which also squares to $-1$.

\paragraph{Spinor operators and the mapping}
Hestenes takes a different approach to the interpretation of spinors. Rather than focusing on the ideal element itself, he focuses on the multivector representing it, which can be interpreted in terms of geometrical operations. Thus, while an algebraic spinor is an element of the form $Mf$, with $M\in\mathrm{Cl}_{\mathbb{C}}(1,3)$ and $f$ as defined in \eqref{eq:primitive_idempotent}, we now seek a real even representative of this ideal element~\cite{Hestenes1967,Rodrigues2004}.

To justify this, we can show how such a multivector can always be replaced by an even multivector. Starting by noting that
\begin{equation}
    \begin{gathered}
    \gamma^0\frac{1}{2}(1+\gamma^0)
    =\frac{1}{2}(1+\gamma^0),\\
    \gamma^0 f=f,
    \end{gathered}
\end{equation}
we can map every element of the odd subspace to an element of the even one by multiplying it from the right by $\gamma^0$,
\begin{align}
    \mathrm{Cl}_{\mathbb{R}}(1,3)f
    &=\mathrm{Cl}_{\mathbb{R}}^+(1,3)f
      +\mathrm{Cl}_{\mathbb{R}}^-(1,3)f
      \nonumber\\
    &=\mathrm{Cl}_{\mathbb{R}}^+(1,3)f
      \nonumber\\
    &\quad+\underbrace{\mathrm{Cl}_{\mathbb{R}}^-(1,3)\gamma^0}
       _{\subseteq\,\mathrm{Cl}_{\mathbb{R}}^+(1,3)}f
      \nonumber\\
    &=\mathrm{Cl}_{\mathbb{R}}^+(1,3)f,
    \label{eq:hestenes_even_ideal}
\end{align}
where $\mathrm{Cl}_{\mathbb{R}}^-(1,3)$ denotes the odd-grade subspace. Furthermore, given $M=A+IB$, with $A,B\in\mathrm{Cl}_{\mathbb{R}}(1,3)$, \eqref{eq:hestenes_complex_action} gives $Mf=(A+B\gamma^{21})f$. This, together with \eqref{eq:hestenes_even_ideal}, yields a real even representation of any element of the complex minimal left ideal.

Since $f$ acts as a projector, the map $M\mapsto Mf$ from the full complexified algebra onto the spinor space is surjective but not injective; many multivectors project to the same spinor. Its restriction to the real even subalgebra, however, is both surjective and injective, since the two spaces have the same real dimension. Thus, for any Dirac spinor $\Psi$ in the ideal, there exists a unique real even multivector $\Psi_H$ such that
\begin{equation}
    \boxed{\Psi=\Psi_H f,\qquad
    \Psi_H\in\mathrm{Cl}_{\mathbb{R}}^+(1,3).}
    \label{eq:hestenes_spinor_embedding}
\end{equation}
Such a representative, in the chosen spin frame, will be referred to as a Hestenes spinor. The complex-linear endomorphisms of the ideal are thus identified with the real-linear endomorphisms of the even subalgebra that commute with right multiplication by $\gamma^{21}$. Its algebra is spanned by
\begin{equation}
    \begin{split}
    \mathrm{Cl}_{\mathbb{R}}^+(1,3)
    ={}&\operatorname{span}_{\mathbb{R}}
    \Bigl\{
        1,\;
        \underbrace{\gamma^{10},\gamma^{20},\gamma^{30}}_{\text{timelike bivectors}},\\
        &\quad\underbrace{\gamma^{12},\gamma^{13},\gamma^{23}}_{\text{spacelike bivectors}},\;
        \gamma^{0123}
    \Bigr\}.
    \end{split}
    \label{eq:hestenes_algebra}
\end{equation}
The spacelike basis bivectors square to $-1$ and generate rotations, while the timelike ones square to $+1$ and generate boosts. The eight real coefficients therefore account for all the degrees of freedom of the original Dirac spinor.

\paragraph{Spin frames and bilinear covariants}
When dealing with geometrical spinors such as Hestenes spinors, it is useful to think in terms of a local spin frame. This is an orthonormal spacetime frame carried by the spinor, distinct from the coordinate basis used to describe the position dependence of the wavefunction. One can recover several local observables by letting the spinor act on the reference spacetime basis vectors and bivectors.

At points where the spinor is regular, i.e., $\Psi_H\widetilde{\Psi}_H\neq 0$, it admits the Lorentz-invariant decomposition~\cite{Hestenes1975,Doran1996}
\begin{equation}
    \boxed{\Psi_H=\sqrt{\rho}\,R\,
        e^{\frac{\beta}{2}\gamma^{0123}},\qquad
        R\widetilde{R}=1.}
    \label{eq:hestenes_polar_decomposition}
\end{equation}
Here, $\gamma^{0123}=\gamma^0\gamma^1\gamma^2\gamma^3$ is the spacetime pseudoscalar, the tilde denotes reversion, $R$ is a Lorentz rotor defining the local spin frame $\Gamma^\mu=R\gamma^\mu\widetilde{R}$, and $\sqrt{\rho}$ is the amplitude of the spinor in its local rest frame. The Yvon--Takabayasi angle $\beta$~\cite{Takabayasi1957} determines the relative contributions of the scalar and pseudoscalar bilinears, since $\Psi_H\widetilde{\Psi}_H=\rho e^{\beta\gamma^{0123}}$. Although it characterises the local relativistic spinor structure, it is not, in general, a measure of the mixing of positive- and negative-energy eigenstates.

If we wish to make the ordinary complex phase explicit, we can further write
\begin{equation}
    \begin{gathered}
    \Psi_H=\sqrt{\rho}\,R_0\,
    e^{\frac{\beta}{2}\gamma^{0123}}
    e^{\frac{\theta}{2}\gamma^{21}},\\
    R=R_0 e^{\frac{\theta}{2}\gamma^{21}},
    \end{gathered}
    \label{eq:hestenes_phase_decomposition}
\end{equation}
where the last factor corresponds to the complex phase $e^{I\theta/2}$. Geometrically, it is a rotation through $\theta$ in the reference $xy$ plane, oriented by $\gamma^{12}$. The phase is already contained in the six degrees of freedom of $R$; it is not an additional degree of freedom. To make the split unique locally, the remaining transverse orientation of $R_0$ must be fixed.

It is important to remark that when dealing with relativistic quantum chemistry, there are two distinct spaces to take into account. One is the base space, in our case parametrised by $\vec{r}\in\mathbb{R}^3$, and the other is the spinor fibre, within which the local spacetime spin frame $\{\Gamma^\mu\}$ is encoded. The latter may vary from point to point without changing the coordinate basis of the former.

Each spinor contains a large amount of geometrical information, which comes in the form of the bilinear covariants. These quantities can also be calculated in the complex and hypercomplex formulations, but their geometrical interpretation is particularly transparent in the Hestenes formalism. Denoting by $\Psi_D$ the conventional Dirac column corresponding to $\Psi=\Psi_H f$, defining $\overline{\Psi}_D=\Psi_D^\dagger\gamma^0$ and $\gamma^5=I\gamma^{0123}$ in the matrix representation, we have~\cite{Hestenes1975,Doran1996}
\begin{align}
    s &= \overline{\Psi}_D\Psi_D
       =\operatorname{Sc}(\Psi_H\widetilde{\Psi}_H),
       \nonumber\\
    p &= I\overline{\Psi}_D\gamma^5\Psi_D
       =-\operatorname{Sc}(
           \Psi_H\gamma^{0123}\widetilde{\Psi}_H),
       \nonumber\\
    J &= J^\mu\gamma_\mu
       =\Psi_H\gamma^0\widetilde{\Psi}_H,
       \nonumber\\
    K &= K^\mu\gamma_\mu
       =-\Psi_H\gamma^3\widetilde{\Psi}_H,
       \nonumber\\
    S &=\frac{1}{2}S^{\mu\nu}\gamma_\mu\gamma_\nu
       =\Psi_H\gamma^{12}\widetilde{\Psi}_H,
       \label{eq:hestenes_bilinears}
\end{align}
where $\operatorname{Sc}$ extracts the scalar part, $\gamma_\mu=\eta_{\mu\nu}\gamma^\nu$, repeated spacetime indices are summed, and the matrix conventions for the vector, axial vector and antisymmetric tensor are
\begin{equation}
    \begin{aligned}
        J^\mu&=\overline{\Psi}_D\gamma^\mu\Psi_D,\qquad
        K^\mu=\overline{\Psi}_D\gamma^\mu\gamma^5\Psi_D,\\
        S^{\mu\nu}
        &=\frac{I}{2}\overline{\Psi}_D
            [\gamma^\mu,\gamma^\nu]\Psi_D.
    \end{aligned}
    \label{eq:hestenes_bilinear_conventions}
\end{equation}
In particular, $J^0=\Psi_D^\dagger\Psi_D$ is the probability density in the laboratory frame, $cJ^k$ are the spatial components of the probability current, and $K$ and $S$ encode the spin polarisation and tensor bilinear, respectively. The quantities $s$ and $p$ determine $\rho=\sqrt{s^2+p^2}$ and, for a regular spinor, $s=\rho\cos\beta$ and $p=\rho\sin\beta$.

Although there are 16 real bilinear components in total, they are not independent. The Fierz identities can be expressed particularly compactly in this geometrical formulation~\cite{Rodrigues2004,Doran1996}:
\begin{equation}
    \begin{aligned}
        J^2&=s^2+p^2,\qquad K^2=-J^2,\\
        J\cdot K&=0,\qquad
        J\wedge K=(p+s\gamma^{0123})S.
    \end{aligned}
    \label{eq:hestenes_fierz}
\end{equation}
The bilinears are invariant under a common phase change of the spinor and, in the regular case, encode seven of its eight real degrees of freedom.

From the form taken by the bilinear covariants in the Hestenes formalism, we can see how the spinor encodes a local Lorentz transformation and a stretch, together with a pseudoscalar factor associated with the Yvon--Takabayasi angle, as shown in \eqref{eq:hestenes_polar_decomposition}. In the local rest frame of the electron, the probability current is directed entirely along the timelike direction $\gamma^0$, while, by construction, we choose the reference spin direction to lie along the third spatial axis. This defines an oriented spin plane, namely the $xy$ plane, represented by the bivector $\gamma^{12}$. As already mentioned, the corresponding bilinear covariants in the laboratory frame can be recovered through the double-sided action of the spinor on these reference geometrical entities ($\gamma^0$, $\gamma_3$, and $\gamma^{12}$), making their geometrical interpretation particularly transparent.

\paragraph{Inner product}
As mentioned in the previous sections, we need to find the correct operation to reproduce the complex-valued Hermitian inner product between spinors. Given the way we have redefined the action of the complex imaginary unit, we can recover the inner product by projecting the multivector product onto the plane spanned by $1$ and $\gamma^{21}$. Denoting by $\Phi_D$ and $\Phi_H$ the conventional and Hestenes representations of a second spinor, respectively, and defining $\Psi_H^\dagger=\gamma^0\widetilde{\Psi}_H\gamma^0$, we obtain~\cite{Doran1996}
\begin{eqfit}
    \boxed{
    \begin{aligned}
        \Psi_D^\dagger(x)\Phi_D(x)
        ={}&\operatorname{Sc}\left(\Psi_H^\dagger(x)\Phi_H(x)\right)\\
        &-I\operatorname{Sc}\left(
            \Psi_H^\dagger(x)\Phi_H(x)\gamma^{21}\right).
    \end{aligned}}
    \label{eq:hestenes_inner_product}
\end{eqfit}
The usual orbital overlap is obtained by integrating this expression over $\mathbb{R}^3$. Although on paper this looks more cumbersome than working directly with complex numbers, its evaluation is rather straightforward computationally. Only two coefficients of the geometric product are required, and, due to the multiplication rules of the algebra, there is no need to evaluate the full multivector product. In particular, for the norm, only the sum of the squares of the eight real coefficients is needed.

\paragraph{Dirac equation}
We can now translate the Dirac equation into the framework of the real even subalgebra. As we have seen, multiplication by $I$ is replaced by right multiplication by $\gamma^{21}$. Moreover, the action of a spacetime vector $\gamma^\mu$ on $\Psi_H$ results in an odd multivector. As we have already seen, this is easily remedied by multiplying from the right by $\gamma^0$, since $\gamma^0 f=f$. In particular, the rest-mass energy term in the Dirac Hamiltonian contains $\beta_{\mathrm D}=\gamma^0$. Its action is thus given by $\gamma^0\Psi_H\gamma^0$. Since $(\gamma^0)^2=1$, this has the effect of changing the sign of all components that anticommute with $\gamma^0$, while leaving the commuting ones untouched. In the Dirac basis, the former correspond to the bottom two components, and the latter to the top two. These are the negative and positive eigenspaces of $\beta_{\mathrm D}$, respectively, which coincide with the corresponding free-particle energy eigenspaces only at zero momentum.

The embedding of the Dirac operators as endomorphisms of the real even subalgebra is therefore realised by~\cite{Hestenes1975,Doran1996}
\begin{equation}
    \boxed{
    \begin{aligned}
        I\Psi &\longleftrightarrow \Psi_H\gamma^{21},\\
        \gamma^\mu\Psi &\longleftrightarrow
            \gamma^\mu\Psi_H\gamma^0,\\
        \beta_{\mathrm D}\Psi &\longleftrightarrow
            \gamma^0\Psi_H\gamma^0,\\
        \alpha_k\Psi &\longleftrightarrow
            \gamma^0\gamma^k\Psi_H.
    \end{aligned}}
    \label{eq:hestenes_dirac_endomorphisms}
\end{equation}
Here $\alpha_k=\gamma^0\gamma^k$, with $k=1,2,3$. For a scalar electrostatic potential $V(x)$, the Dirac Hamiltonian in atomic units ($\hbar=1$) then reads
\begin{eqfit}
    \boxed{
    \begin{aligned}
        \hat{H}_D^{\mathrm{H}}\Psi_H(x)
        ={}& V(x)\Psi_H(x)\\
          &+mc^2\gamma^0\Psi_H(x)\gamma^0\\
         &-c\sum_{k=1}^3\gamma^0\gamma^k
          \frac{\partial\Psi_H(x)}{\partial x^k}\gamma^{21}.
    \end{aligned}}
    \label{eq:hestenes_dirac_hamiltonian}
\end{eqfit}
In the implementation, the stored multivector is related to the above Hestenes spinor by $X=\gamma^0\Psi_H\gamma^0$. This leaves the actions of $I$ and $\beta_{\mathrm D}$ unchanged, while the action of $\alpha_k$ on $X$ becomes left multiplication by $\gamma^0\gamma_k$, where $\gamma_k=-\gamma^k$ for spatial indices. The inner product in \eqref{eq:hestenes_inner_product} is unchanged by this transformation; the bilinears in \eqref{eq:hestenes_bilinears} can be evaluated after transforming back to $\Psi_H$.

Comparing this with the biquaternionic embedding in \eqref{eq:biquaternion_dirac_endomorphisms} and \eqref{eq:biquaternion_dirac_hamiltonian}, we see that, even though the underlying real algebras are isomorphic and both account for the same eight real coefficients, the embedding of the spinor and the action of the Dirac operators are realised differently. In particular, the complex imaginary unit is represented by a central element in the biquaternionic formulation, whereas it acts on the right via a spatial bivector in the Hestenes formalism. The choice of embedding thus makes certain operations more straightforward, while others require care with both the order and the side of multiplication.

\section{Multiwavelet basis framework}

While most developments in quantum chemistry have been based on atomic orbital (AO) basis sets, multiwavelets (MWs) provide a real-space alternative based on multiresolution analysis (MRA), whereby the basis is adapted to the function being represented. This flexibility is particularly attractive when exploring different formulations of the relativistic electronic structure problem~\cite{Masotti2026SWORD}.

To understand how such adaptivity comes about, let us consider the construction of the MW basis in one dimension, following Alpert~\cite{Alpert1011370524016,Alpert101006jcph20027160}. One starts from a set of orthonormal polynomials $\phi_i(x)$, defined on $[0,1]$ and zero elsewhere, e.g., normalised Legendre polynomials of degree $i=0,\ldots,k$. By dyadically refining the interval, one obtains the so-called scaling functions
\begin{equation}
    \phi_{il}^n(x)=2^{n/2}\phi_i(2^n x-l),
    \label{eq:mw_scaling_functions}
\end{equation}
where $n$ denotes the scale and $l=0,\ldots,2^n-1$ identifies the interval $[l/2^n,(l+1)/2^n]$ on which the function is supported. This construction gives rise to a nested sequence of scaling spaces $V_0\subset V_1\subset\cdots$, whose union is dense in $L^2([0,1])$. The wavelet space $W_n$ is defined as the orthogonal complement of $V_n$ in $V_{n+1}$, such that $V_{n+1}=V_n\oplus W_n$. Thus, the projection $f_N$ of a function $f$ onto $V_N$ can be written as
\begin{equation}
    \begin{aligned}
        f_N(x)&=\sum_{i=0}^k\sum_{l=0}^{2^N-1}
        s_{il}^N\phi_{il}^N(x)\\
        &=\sum_{i=0}^k s_i^0\phi_i(x)\\
        &\quad+\sum_{n=0}^{N-1}\sum_{l=0}^{2^n-1}\sum_{i=0}^k
        d_{il}^n\psi_{il}^n(x),
    \end{aligned}
    \label{eq:mw_expansion}
\end{equation}
where $s_{il}^n$ and $d_{il}^n$ are the scaling and wavelet coefficients, respectively, and $\psi_{il}^n$ are the wavelet basis functions spanning $W_n$.

It is interesting to note how the wavelet coefficients effectively encode the information gained by going from one scale to the next. Since the wavelets are orthogonal to polynomials up to degree $k$ within their support (vanishing moments), these coefficients rapidly decay in regions where the function is smooth. In three dimensions, the basis is constructed through tensor products of the one-dimensional basis functions, giving rise to an adaptive octree. By using the wavelet coefficients as local error indicators, one can recursively refine the grid according to a prescribed precision $\epsilon$, e.g., close to the nuclei, while retaining a coarser description elsewhere. Different orbitals, densities and potentials can therefore be represented on different grids, which can themselves evolve throughout the calculation~\cite{Alpert101006jcph20027160,bjorgve_vampyr_2024}.

Another attractive feature of MWs is the sparsity of many integral operators in their so-called non-standard form, which allows the contributions at different scales to be treated separately. Furthermore, by approximating the Poisson and bound-state Helmholtz kernels as sums of Gaussians, one can exploit their separability in Cartesian coordinates to perform the corresponding convolutions efficiently~\cite{Frediani2013_Helmholtz_poissan}. These features, together with precision-driven mathematical operations, considerably narrow the gap between the working equations and their numerical implementation. The main disadvantage, however, is that even an adaptive MW representation may require substantially more coefficients and memory than an AO representation, particularly at moderate precision. Moreover, the piecewise-polynomial nature of the basis requires particular care when applying differential operators~\cite{Wind_2023,bjorgve_vampyr_2024}.

The numerical machinery employed in the present work is provided by \mrcpp{} (MultiResolution Computation Program Package)~\cite{MRCPP}, a general-purpose C++ library for the representation and manipulation of functions and operators in a MW basis. Originally developed as part of \mrchem{} and subsequently separated into its own library, \mrcpp{} constitutes the mathematical backbone of this established electronic structure code~\cite{Wind_2023}. The underlying multiwavelet operations are exposed to Python through \vampyr{} (Very Accurate MultiResolution Python Routines)~\cite{bjorgve_vampyr_2024}, providing a convenient environment for prototyping new methods before their implementation at the C++ level.

\section{Solving the Dirac equation in a multiwavelet basis}

Since MWs are particularly well suited for the solution of Poisson and bound-state Helmholtz equations in their integral form, we can manipulate the Dirac equation in such a way as to obtain a Laplacian from the first-order differential operator present in the Dirac Hamiltonian.

Regardless of the representation, we can group the Dirac Hamiltonian into a free part $\hat h_0=c\vec{\alpha}\cdot\vec{p}+\beta mc^2$ and a potential part $\hat V$. For an orbital of energy $E$, including its rest energy, the Dirac equation can then be written as
\begin{equation}
    (\hat h_0-E)\Psi=-\hat V\Psi.
    \label{eq:mw_dirac_rearranged}
\end{equation}
By making use of the algebraic relations governing the Dirac matrices (or their corresponding endomorphisms), one obtains
\begin{equation}
    \begin{aligned}
        (\hat h_0-E)(\hat h_0+E)
        &=c^2(-\nabla^2+\mu^2)\mathbb{I},\\
        \mu^2&=\frac{m^2c^4-E^2}{c^2},
    \end{aligned}
    \label{eq:mw_dirac_factorization}
\end{equation}
where $\mathbb{I}$ is the identity operator on the spinor space. Following the construction of the relativistic Green's function by Blackledge and Babajanov~\cite{BlackledgeBabajanov2013} and its bound-state formulation by Beylkin et al.~\cite{BeylkinAndersonHarrison2021}, it is thus possible to express the inverse of the shifted free Dirac operator as
\begin{equation}
    (\hat h_0-E)^{-1}
    =\frac{1}{c^2}(\hat h_0+E)(G_{\mu}\star),
    \label{eq:mw_dirac_inverse}
\end{equation}
where
\begin{equation}
    \begin{split}
    (G_{\mu}\star f)(\vec{r})={}&\\
    &\int_{\mathbb{R}^3}
    \frac{\exp(-\mu\lvert\vec{r}-\vec{r}'\rvert)}
         {4\pi\lvert\vec{r}-\vec{r}'\rvert}
    f(\vec{r}')\,\mathrm{d}^3r'.
    \end{split}
    \label{eq:mw_dirac_helmholtz}
\end{equation}
Here, $G_{\mu}\star$ denotes convolution with the scalar bound-state Helmholtz kernel, which acts identically on each spinor component. The inverse in Eq.~\eqref{eq:mw_dirac_inverse} is well defined for energies in the gap of the free Dirac operator, $\lvert E\rvert<mc^2$, for which we take $\mu>0$. Here we are interested in the positive-energy electronic bound states. This factorisation has already been employed to solve the four-component Dirac equation in a MW framework for the standard representation~\cite{Anderson2019,masotti2026}, as well as in the two-component SWORD formulation~\cite{Masotti2026SWORD}.

The Dirac equation is consequently solved in an iterative manner, starting from a properly embedded guess function for the electronic states. At each iteration $n$, the wavefunction is acted upon by the potential operator $\hat V^{(n)}$ to give the source term $\hat V^{(n)}\Psi^{(n)}$. This is then convolved with $G_{\mu^{(n)}}$ and the resulting function is passed to the operator $-\frac{1}{c^2}(\hat h_0+E^{(n)})$, giving the unnormalised wavefunction for the next step in the iterative procedure,
\begin{equation}
    \begin{split}
    \widetilde\Psi^{(n+1)}
    ={}&-\frac{1}{c^2}(\hat h_0+E^{(n)})\\
    &\times\bigl[G_{\mu^{(n)}}\star(\hat V^{(n)}\Psi^{(n)})\bigr],
    \end{split}
    \label{eq:mw_dirac_update}
\end{equation}
where $\mu^{(n)}$ is computed from Eq.~\eqref{eq:mw_dirac_factorization} using the current orbital energy $E^{(n)}$. In this way, the derivatives contained in $\hat h_0$ are applied after the convolution, avoiding the need to differentiate the source term directly~\cite{Anderson2019,masotti2026}, which can otherwise lead to excessive refinement~\cite{Masotti2026SWORD}. For a single electron, the resulting function is then normalised and the orbital energy is updated from the expectation value of the Hamiltonian.

In the many-electron case, the potential is rebuilt from the occupied spinors at each self-consistent field (SCF) iteration, $\hat V=\hat V_{\mathrm{nuc}}+\hat J-\hat K$, where $\hat J$ and $\hat K$ are the Coulomb and exchange operators, respectively. By diagonalising the Fock matrix in the occupied subspace and rotating the spinors accordingly, one obtains an orbital energy $E_i$ and hence a corresponding $\mu_i$ for each occupied spinor $\Psi_i$. Equation~\eqref{eq:mw_dirac_update} is then applied to each of these spinors, and the resulting set is orthonormalised.

\begin{figure*}[tb]
    \centering
    \resizebox{\textwidth}{!}{%
    \begin{tikzpicture}[
        font=\small,
        box/.style={
            draw=black!70,
            line width=0.5pt,
            rounded corners=3pt,
            fill=black!2,
            align=center,
            text width=3.9cm,
            minimum height=18mm,
            inner sep=2mm
        },
        terminal/.style={box,fill=black!9},
        decision/.style={
            box,fill=white,draw=black,line width=0.75pt
        },
        flow/.style={
            -{Stealth[length=2mm]},line width=0.6pt
        }
    ]

        \node[terminal] (guess) at (0,0)
            {Initial spinors\\
             $\{\Psi_i^{(0)}\}$};

        \node[box] (build) at (4.95,0)
            {Build $\hat V$ and diagonalise\\
             the Fock matrix\\
             $E_i,\ \mu_i$};

        \node[box] (conv) at (9.90,0)
            {Helmholtz convolution\\
             $Q_i=G_{\mu_i}\star(\hat V\Psi_i)$};

        \node[box] (update) at (14.85,0)
            {Dirac update\\
             $\widetilde\Psi_i=-c^{-2}(\hat h_0+E_i)Q_i$};

        \node[box] (ortho) at (14.85,-2.8)
            {Orthonormalise\\
             $\{\Psi_i^{(n+1)}\}$};

        \node[decision] (check) at (9.90,-2.8)
            {Converged?\\
             \footnotesize Orbital and energy changes};

        \node[terminal] (done) at (4.95,-2.8)
            {Converged spinors\\ and energy};

        \draw[flow] (guess) -- (build);
        \draw[flow] (build) -- (conv);
        \draw[flow] (conv) -- (update);
        \draw[flow] (update) -- (ortho);
        \draw[flow] (ortho) -- (check);

        \draw[flow] (check)
            -- node[above,font=\scriptsize]{Yes} (done);

        \draw[flow] (check.north)
            -- (9.90,-1.6)
            -- node[above,font=\scriptsize]
               {No: $n\leftarrow n+1$} (4.95,-1.6)
            -- (build.south);

    \end{tikzpicture}%
    }
    \caption{Schematic representation of the Green's-function
    SCF procedure for the Dirac--Fock equations.
    Iteration indices are omitted for clarity.}
    \label{fig:mw_dirac_scf}
\end{figure*}
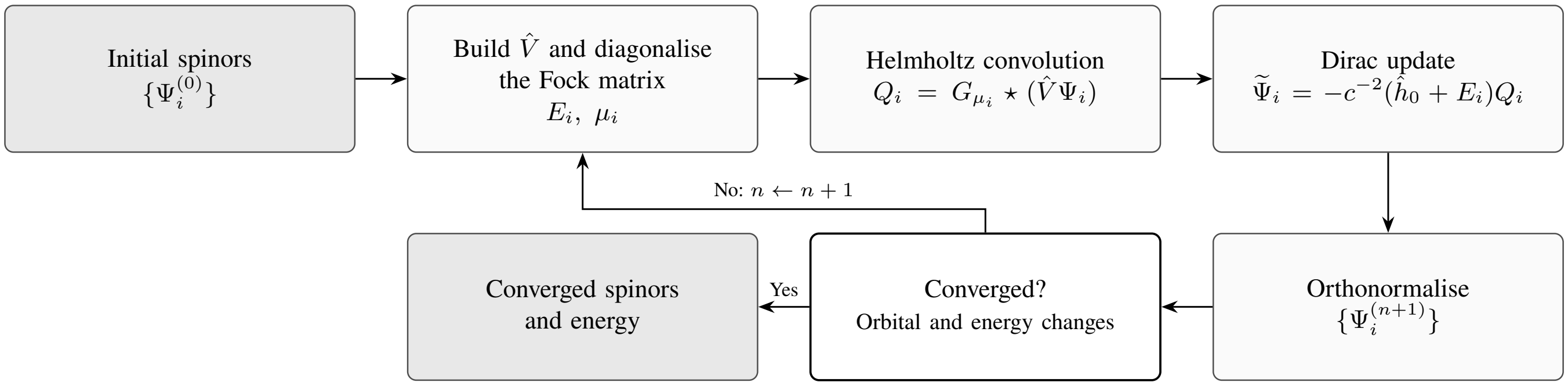

The difference between the spinors at two subsequent steps can then be computed, accounting for arbitrary phases and rotations within the occupied space. The norm of the difference is used as a convergence criterion, with a threshold chosen in accordance with, but not necessarily equal to, the precision parameter of the MRA. In practice, one may employ damping or convergence accelerators; it is therefore useful to also monitor the integral-equation residual. Further checks monitoring the update in the total electronic energy can be used to assess convergence, excluding the rest-energy contribution if a relative criterion is employed. The SCF procedure is summarized in Fig.~\ref{fig:mw_dirac_scf}.

\section{Implementation}\label{sec:implementation}

\subsection{How many grids for one orbital?}\label{sec:impl_layouts}

Let us take a Dirac orbital in its usual column representation. In \mrcpp{} we can store it directly as a \texttt{Comp\allowbreak Function<3>} with four complex-valued trees, one for each component. This is our reference (4c). Figure~\ref{fig:layouts} illustrates the four storage schemes. We use the public operations supplied by the library~\cite{MRCPP}. The Dirac--Fock driver assembling these operations was written for this work. In particular, operations such as the multiplication of an orbital by a scalar potential are performed on its constituent trees.

What happens if we store the two entries of the large two-spinor on the same grid? The quaternionic representation suggests a way of doing precisely this. We associate one quaternion with the large component and another with the small one, obtaining two independently adaptive trees (2q). Taking this argument one step further, we can store the whole orbital on a single grid, either as the biquaternion of Eq.~\eqref{eq:biquaternion_packing} (1B) or as the Dirac--Hestenes spinor of Eq.~\eqref{eq:hestenes_spinor_embedding} (1H), with the storage convention given after Eq.~\eqref{eq:hestenes_dirac_hamiltonian}.

\begin{widefigure}[tb]
    \centering
    \includegraphics[width=\layoutwidth]{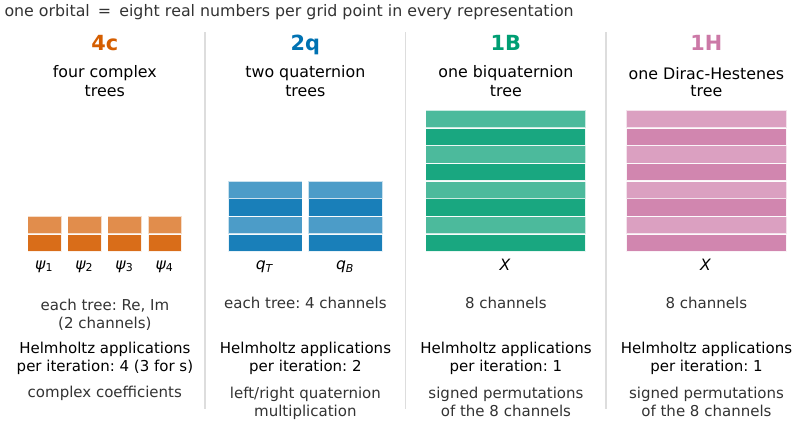}
    \caption{Four representations of one Dirac orbital. Each block denotes an independently adaptive tree and each cell a real coefficient channel. The two single-tree representations use the same tree type, with different embeddings of the spinor and its operators.}
    \label{fig:layouts}
\end{widefigure}

There is a simple way of seeing why this distinction matters. Consider a box $b$ and collect the eight real coefficients of a given wavelet mode $a$ of the orbital in a vector $d_{ba}$. The squared norm of the detail on this box, summed over all modes and channels, is
\begin{eqfit}
    D_b^2=\sum_a\lVert d_{ba}\rVert_2^2
         =\sum_a\lVert U d_{ba}\rVert_2^2,
    \qquad U^{\mathsf T}U=\mathbb I_8 .
    \label{eq:joint_detail}
\end{eqfit}
Thus, if we change the spinor coordinates by a constant orthogonal transformation $U$, a refinement decision based on $D_b$ and the norm of the orbital is unchanged. The same need no longer hold if we make this decision separately for each component, since a change of coordinates may redistribute the detail among them. This observation concerns a given set of coefficients on the same candidate boxes. In an actual calculation, products and intermediate truncations also enter the construction of the grids.

\subsection{Multivector-valued trees}\label{sec:impl_multivector}

We have extended \mrcpp{} so that the coefficients of a function tree can be multivectors. A quaternionic coefficient has four real channels and an even multivector of spacetime algebra has eight. In both cases a channel is associated with a basis blade. Encoding the generators of each blade by a bit mask allows us to generate the multiplication table at compile time from the metric. We checked the products against the Geometric Algebra Template Library (\GATL{})~\cite{GATL}.

A full product of two eight-channel multivectors requires 64 real multiplications at a point. How often do we actually need the full product? Multiplying an orbital by the nuclear potential, for instance, requires only eight. The action of a Dirac matrix or of time reversal is simpler still. Each coefficient is sent to another channel, possibly with a change of sign (Tables~\ref{tab:si_perm_h} and~\ref{tab:si_perm_b}). We can therefore account for these operations while filling the output tree. Likewise, the real scalar Helmholtz kernel acts on all the channels of a tree in a single traversal, with a convolution for each real channel.

\subsection{What the quaternionic overlap contains}\label{sec:impl_exchange}

In deriving the complex inner product of two quaternionic spinors we projected out two of the four real coefficients. What information did we discard? To answer this question, let $\Psi_i$ and $\Psi_j$ be two representatives of occupied Kramers pairs. At a given point in space define
\begin{equation}
    a_{ij}=\Psi_i^\dagger\Psi_j,\qquad
    b_{ij}=(\hat{\mathcal T}\Psi_i)^\dagger\Psi_j .
    \label{eq:exchange_overlaps}
\end{equation}
For either two-spinor block, let us use the conventions of Sec.~\ref{sec:Quaternionic} and multiply the quaternions $q_i=z_{i\alpha}+\mathbf j z_{i\beta}$ and $q_j=z_{j\alpha}+\mathbf j z_{j\beta}$. We find
\begin{equation*}
    \begin{split}
    \overline q_i q_j={}&(z_{i\alpha}^*z_{j\alpha}+z_{i\beta}^*z_{j\beta})\\
      &+\mathbf j(z_{i\alpha}z_{j\beta}-z_{i\beta}z_{j\alpha}).
    \end{split}
\end{equation*}
Adding the contributions from the top and bottom spinors, we thus obtain
\begin{equation}
    \boxed{\begin{aligned}
      &\overline q_{i,T}q_{j,T}+\overline q_{i,B}q_{j,B}\\
      &\quad=a_{ij}+\mathbf j b_{ij}.
    \end{aligned}}
    \label{eq:quaternion_exchange}
\end{equation}
The two extra real coefficients give precisely the overlap with the Kramers partner. This is the second pair density needed for exchange.

Indeed, writing $\mathcal C[f](\mathbf r)=\int f(\mathbf r')/
|\mathbf r-\mathbf r'|\,\mathrm d^3r'$ for the Coulomb convolution, the contribution of pair $i$ to the exchange operator acting on $\Psi_j$ is
\begin{equation}
    \hat K_i\Psi_j=\Psi_i\,\mathcal C[a_{ij}]
       +(\hat{\mathcal T}\Psi_i)\,\mathcal C[b_{ij}].
    \label{eq:pair_exchange}
\end{equation}
Since the kernel is real, we can convolve the quaternion in Eq.~\eqref{eq:quaternion_exchange} directly. In 4c the two complex functions are formed and convolved separately. In 2q, 1B and 1H they are formed together on one quaternionic tree. Both procedures involve four real channels, but the grids on which we perform these operations can be quite different.

For $i=j$, $b_{ii}=0$ and $a_{ii}$ is the density of one representative. A doubly occupied Kramers pair therefore leaves one real Coulomb term after cancellation of self-interaction~\cite{SaueJensen1999}. For two occupied pairs we need two such real densities and the interpair density of Eq.~\eqref{eq:quaternion_exchange}. For a single electron the Coulomb and exchange terms cancel altogether.

The drivers exploit the symmetry of the states considered here in slightly different ways. In particular, 4c constructs the partner explicitly during the iteration, whereas the single-tree drivers apply its signed permutation as needed. The treatment of the occupied subspace and the storage convention used for the comparison are described in the Supporting Information.

\section{Results}\label{sec:results}

\subsection{Computational details}\label{sec:results_settings}

Previous studies have established the use of multiwavelets for four-component calculations~\cite{Anderson2019,masotti2026} and for propagation in the Weyl basis~\cite{Masotti2026SWORD}. Here we take as reference the results obtained with the standard \compfunc{} approach in \mrcpp{} and change the way in which we represent and manipulate the spinors. Throughout this work, 4c denotes this particular implementation. All four retain the eight real degrees of freedom of the Dirac spinor.

We consider the H-, He- and Be-like series up to $Z=80$, together with LiH and HgH$^{77+}$ at internuclear distances of 3.015 and 3.337~bohr, respectively. The latter two systems allow us to compare a light and a heavy two-centre problem while keeping the number of electrons fixed at four. We use Hartree atomic units, the Dirac--Coulomb Hamiltonian and Gaussian nuclear charge distributions (Table~\ref{tab:si_nuclear}). Energies are quoted with the electronic rest energy subtracted. For the molecules we report electronic energies, excluding nuclear repulsion.

All calculations use interpolating multiwavelets of order $k=7$, the ABGV derivative~\cite{Alpert101006jcph20027160} and a box of $[-16,16]^3$~bohr. Following the usual notation~\cite{Jensen2017,masotti2026}, MW$n$ denotes a requested relative precision $\epsilon=10^{-n}$. We use MW3, MW4 and MW5 for each of the 18 systems, and MW6 for hydrogen, giving 55 combinations of system and precision. Each tree is refined and cropped relative to its own norm. The norm setting the relative tolerance is therefore that of a complex component in 4c, a large or small two-spinor in 2q and the entire orbital in 1B and 1H.

We use the Green's-function iteration of Fig.~\ref{fig:mw_dirac_scf} with the same initial guess and stopping thresholds, without damping or acceleration. All timings refer to four OpenMP threads on one workstation. Table~\ref{tab:settings} and the accompanying discussion give the numerical settings and the treatment of Kramers symmetry in each driver.

\subsection{Energy comparison to four-components}\label{sec:results_validation}

\begin{figure*}[tbp]
    \centering
    \includegraphics[width=\linewidth]{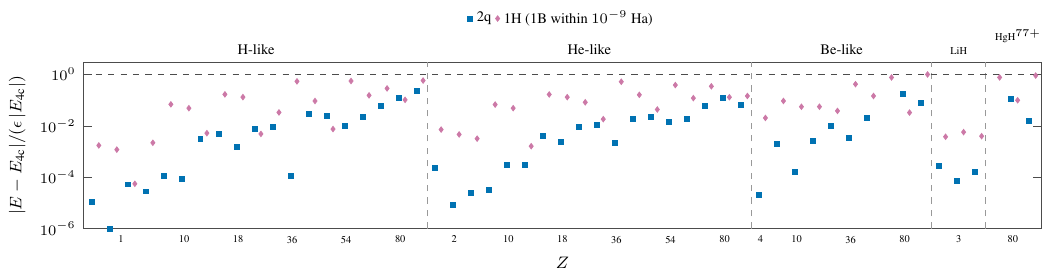}
    \caption{Energy comparison with 4c. Absolute difference from 4c in units of $\epsilon|E_{\mathrm{4c}}|$ for each matched calculation. Within each $Z$ the precision tightens from left to right. We show 1H for the two single-tree representations. The dashed line marks unity.}
    \label{fig:agreement}
\end{figure*}

To compare hydrogen and a heavy ion on the same scale, we express the difference from the \compfunc{} energy $E_{\mathrm{4c}}$ in units of $\epsilon|E_{\mathrm{4c}}|$,
\begin{equation}
    \delta=\frac{|E-E_{\mathrm{4c}}|}{\epsilon |E_{\mathrm{4c}}|}.
    \label{eq:agreement_measure}
\end{equation}
The reference converged in 53 of the 55 cases. Both single-tree representations converged in all 53 and 2q in 51. In every matched comparison $\delta<1$ (Fig.~\ref{fig:agreement}). The largest values are 0.24 for 2q and 0.99 for 1B and 1H (Table~\ref{tab:agreement}). The energies obtained with the two single-tree embeddings differ by at most about $10^{-9}$~Ha. This close agreement is particularly useful as a check of the different representations of the imaginary unit and the Dirac matrices on the same tree.

\subsection{Convergence of the SCF iterations}\label{sec:results_convergence}

The number of iterations differs from that of 4c by at most one in 48 of the 53 comparisons for each single-tree representation and in 48 of 51 for 2q. The exceptions are informative. For Be at MW3 none of the four calculations converges. At MW5 both single-tree calculations converge, while 4c reaches the iteration limit with an energy within $1.6\times10^{-6}$~Ha of theirs and 2q diverges. At MW3, 2q alone fails to converge for Hg$^{76+}$ and HgH$^{77+}$. In the latter case the energy repeatedly returns to a second branch as the grid near Hg changes (Fig.~\ref{fig:scf}b). The individual outcomes are listed in Table~\ref{tab:si_nonconverged}.

\subsection{Gains from the grouping}\label{sec:results_timing}

For each converged comparison we divide the cost of 4c by that of the alternative representation. Thus a time ratio of two means that the latter takes half as long. We use the median of three runs for each implementation and report geometric means of the paired ratios (Table~\ref{tab:ratios}).

\begin{widetable}[tb]
    \caption{Geometric means of cost ratios (4c divided by the indicated representation). Parentheses give the percentage of comparisons with a ratio above unity. The lower block excludes cases with pronounced 4c grid growth. Stored size counts only the converged representatives. Net memory is the peak resident memory less the value after setup.}
    \label{tab:ratios}
    \small
    \begin{adjustbox}{max width=\linewidth,center}
\begin{tabular}{@{}l l ccccc@{}}
\toprule
representation & cases & time & time/iter. & peak mem. & net mem. & stored \\
\midrule
2q & 51 & 1.44 (41) & 1.44 (41) & 3.02 (100) & 3.39 (100) & 0.91 (20) \\
1B & 53 & 1.87 (96) & 1.84 (100) & 2.94 (100) & 3.73 (100) & 0.93 (19) \\
1H & 53 & 1.86 (96) & 1.83 (100) & 2.94 (100) & 3.74 (100) & 0.93 (19) \\
\midrule
\multicolumn{7}{@{}l}{\emph{without the 14 cases with grid growth}} \\
2q & 37 & 1.02 (19) & 1.03 (19) & 2.66 (100) & 2.99 (100) & 0.80 (8) \\
1B & 39 & 1.36 (95) & 1.34 (100) & 2.62 (100) & 3.34 (100) & 0.81 (8) \\
1H & 39 & 1.35 (95) & 1.33 (100) & 2.62 (100) & 3.34 (100) & 0.81 (8) \\
\bottomrule
\end{tabular}

    \end{adjustbox}
\end{widetable}

Both single-tree representations reach convergence sooner than 4c in 51 of 53 cases. Their mean speedups are 1.87 (1B) and 1.86 (1H). For 2q the mean is 1.44, although it is faster in only 41\% of the comparisons. To understand this apparent discrepancy, it is useful to follow a single atomic orbital through the calculation.

\paragraph{Representation of zeros: a cost overview.}
For the $1s$ representative of Ar$^{17+}$ with $m_j=+1/2$, the second entry of the large two-spinor, $\psi_{L,\downarrow}$, vanishes by symmetry. In a separate instrumented run at MW5, its complex tree starts with eight nodes and ends with eight nodes. Looking only at the converged orbital, one would hardly suspect that at the third iteration this same tree contained 6\,152 of the 8\,416 nodes of the orbital. The other three components together accounted for the remaining 2\,264.

A small numerical contribution to $\psi_{L,\downarrow}$ is sufficient to make its own norm a poor reference for refinement. To test this explanation, we repeated the calculation with a modified 4c driver. Only components with a norm below $0.1\,\epsilon$ times the norm of the full input were treated differently in the Helmholtz application and final cropping step (Supporting Information). The tree then retained eight nodes throughout. The two 4c energies differed by less than $10^{-10}$~Ha, while the wall time fell from 718 to 122~s. For comparison, 1H took 111~s in the same series of tests. A similar effect was observed for Ne$^{6+}$ at MW3. These additional runs help explain the behaviour of the standard implementation and are kept separate from the timings in Table~\ref{tab:ratios}.

We observed pronounced growth of the 4c orbital grids during the iterations in 14 cases (Fig.~\ref{fig:cost}). Excluding these gives a second comparison in which 1H is faster in 37 of 39 cases, with a mean speedup of 1.35. In this subset 2q and 4c take about the same time on average. The difference between the one- and four-electron calculations, however, remains substantial.

\paragraph{Orbital storage and peak memory.}
One might expect that storing an orbital on one tree would also make it smaller. For the atomic systems we generally find the opposite. Where one of the four complex components vanishes and the other three occupy similar grids, 4c stores approximately six real coefficients per spatial mode, whereas a single tree stores eight. This simple estimate gives a storage ratio of $6/8$, close to the median for the atoms without grid growth. In LiH, on the other hand, the single-tree orbitals occupy less space at all three precisions.

The peak resident memory of the process is lower for all three alternatives in every matched comparison. Even after excluding the 14 cases with grid growth, the ratio is 2.62 for 1B and 1H and 2.66 for 2q. Peak memory also includes the operators, intermediate functions and, in 4c, explicit Kramers partners. The storage of the converged representatives alone cannot account for the observed difference.

\subsection{Profiling}\label{sec:results_stages}

\begin{figure}[tbp]
    \centering
    \includegraphics[width=\linewidth]{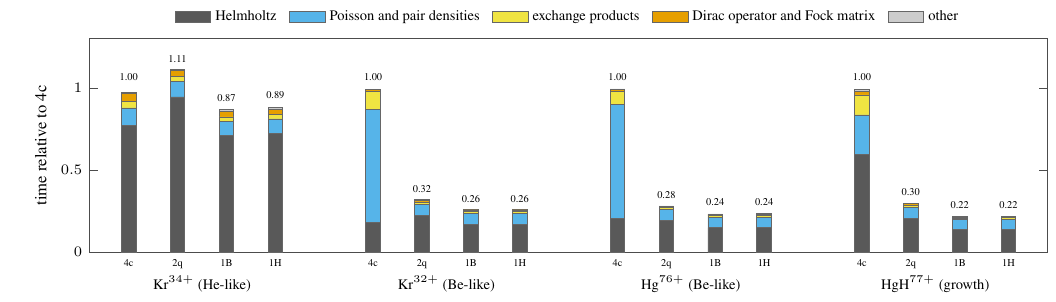}
    \caption{Wall time at MW4, divided by the total 4c time for the same system. Each bar gives the mean over the repeats, with its total indicated above. The Poisson stage includes density and pair-density construction. HgH$^{77+}$ exhibits pronounced 4c grid growth.}
    \label{fig:stages}
\end{figure}

The one-electron systems provide the simplest comparison, since there is no electron--electron interaction. For the 17 cases without grid growth the mean time ratios are 1.14 for 1H and 0.87 for 2q. With two electrons the Helmholtz convolutions still account for most of the 4c time (Fig.~\ref{fig:stages}). Adding a second Kramers pair changes the picture.

Consider Kr$^{32+}$ at MW4. All four calculations take 18 iterations and none shows anomalous orbital growth. Of the 1\,024~s spent in 4c, 704~s are spent forming the densities and solving the Poisson equations. In 1H the corresponding figures are 268 and 68~s. Thus, about 84\% of the time saved comes from this stage alone. Interestingly, 2q spends 69~s in the same stage, even though it keeps the large and small components on separate grids.

What 2q, 1B and 1H have in common here is the quaternionic pair density of Eq.~\eqref{eq:quaternion_exchange}. For Kr$^{32+}$ the two complex pair-density trees together reach 5\,264 nodes, compared with 840 for the quaternionic tree (Table~\ref{tab:poisson_trees}). The difference is larger still for the potentials. In LiH the pair-density trees also differ considerably, but the potential trees are much closer in size and the Poisson times are comparable. The cost therefore depends on the grids on which the potentials are actually constructed. Counting the number of Poisson equations alone would miss this difference.

\begin{table}[t]
    \centering
    \caption{Peak node counts for the interpair densities and the potentials in the Poisson stage. Counts are summed over the corresponding trees at each iteration before taking the maximum. The final two columns give the fraction of the stage spent forming densities. These measurements are from separate instrumented runs.}
    \label{tab:poisson_trees}
    \small
    \begin{adjustbox}{max width=\linewidth,center}
    \begin{tabular}{lrrrrrr}
        \toprule
         & \multicolumn{2}{c}{pair density} & \multicolumn{2}{c}{potential} & \multicolumn{2}{c}{formation} \\
        system & 4c & 1H & 4c & 1H & 4c & 1H \\
        \midrule
        Ne$^{6+}$, MW4 & 2\,960 & 584 & 5\,216 & 984 & 5\% & 7\% \\
        Kr$^{32+}$, MW4 & 5\,264 & 840 & 23\,264 & 1\,432 & 2\% & 7\% \\
        HgH$^{77+}$, MW4 & 8\,400 & 968 & 13\,664 & 1\,688 & 15\% & 7\% \\
        LiH, MW5 & 3\,472 & 744 & 1\,408 & 984 & 24\% & 6\% \\
        \bottomrule
    \end{tabular}
    \end{adjustbox}
\end{table}

\subsection{Exposing the geometrical structure of spinors}\label{sec:results_cov}

So far, we have made use of the algebra to perform a calculation. Let us now take one of the converged orbitals and use the same algebra to look at its structure. In the Dirac--Hestenes representation, the double-sided action of $\Psi_H$ on $\gamma^0$ and $\gamma_3$ gives the current $J$ and the axial vector $K$, respectively (Eq.~\eqref{eq:hestenes_bilinears}). At a regular point, dividing these two vectors by $\rho=\sqrt{s^2+p^2}$ gives two orthogonal directions of the local spacetime frame carried by the spinor~\cite{Hestenes1975,Gull1993,Doran1996}.

\begin{figure*}[tbp]
    \centering
    \includegraphics{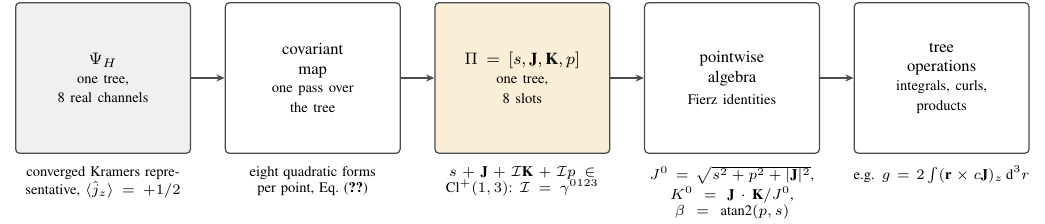}
    \caption{The covariant map. A converged Kramers representative $\Psi_H$ (one tree, eight real channels) is recombined in one pass over the tree into the packed covariant tree $\Pi=[s,\mathbf J,\mathbf K,p]$, where the components are grouped by geometric meaning. The other covariants follow pointwise from the Fierz identities.}
    \label{fig:covmap}
\end{figure*}

To expose this frame we use a covariant map designed for the multivector trees (Fig.~\ref{fig:covmap}). In one pass over the tree, the components of $\Psi_H$ are recombined quadratically and regrouped by geometric grade into the packed multivector $\Pi=s+\mathbf J+\gamma^{0123}\mathbf K+\gamma^{0123} p$, with the scalar $s$, the pseudoscalar $p$ and the spatial parts $\mathbf J$ and $\mathbf K$ stored as eight real channels of one adaptive tree. The remaining covariants follow pointwise from the Fierz identities, for instance $J^0=\sqrt{s^2+p^2+|\mathbf J|^2}$, and the packed fields can be used directly in tree operations such as integrals and curls. Details and numerical checks are given in the Supporting Information. We choose the representative of each Kramers pair with $\langle\hat j_z\rangle=+1/2$, with $z$ along the bond. Its partner has opposite $\mathbf J$ and $\mathbf K$. The following figures thus describe an individual orbital, since both contributions cancel in the closed shell.

\begin{figure*}[tbp]
    \centering
    \includegraphics{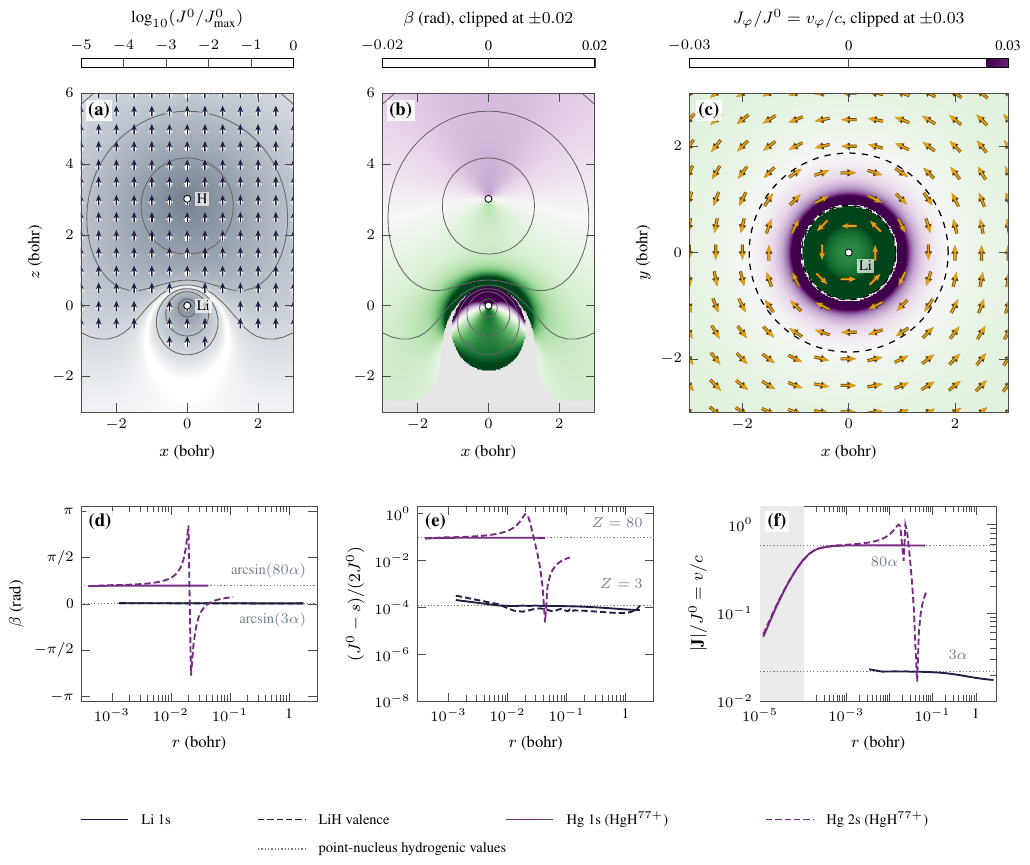}
    \caption{Bilinears of the 1H Kramers representatives at MW5. (a)--(c) LiH valence orbital. In the $xz$ plane we show (a) the density and unit spin vectors and (b) the angle $\beta$, with low-density points masked in grey. (c) Azimuthal current divided by $J^0$ and unit current vectors in the plane through Li perpendicular to the bond. Dashed circles mark reversals. (d,e) $\beta$ and the small-component fraction along the axis away from H for the two orbitals of each molecule. (f) $|\mathbf J|/J^0$ perpendicular to the axis for Li $1s$ and Hg $1s$ and $2s$. Dotted lines give hydrogenic point-nucleus values.}
    \label{fig:cov}
\end{figure*}

\paragraph{Spin-Current interaction study}
Consider the valence orbital of LiH in Fig.~\ref{fig:cov}. The spin density $\mathbf K$ points almost everywhere along the bond in the region of appreciable density. The current $c\mathbf J$ circulates around it. If we move away from Li in the plane perpendicular to the bond, however, we find that the current changes direction twice, at 0.89 and 1.87~bohr. Why should this happen?

In the non-relativistic limit of a real $\sigma$ orbital, the spin contribution to the Gordon decomposition~\cite{Gordon1928} gives $c\mathbf J\simeq\frac12\nabla\times\mathbf K$. With $\mathbf K\simeq J^0\hat{\mathbf z}$ we obtain
\begin{equation}
    \frac{J_\varphi}{J^0}\simeq
    -\frac{1}{2c}\frac{\partial\ln J^0}{\partial r_\perp},
    \label{eq:spin_curl}
\end{equation}
where $r_\perp$ is the distance from the bond axis and $J_\varphi$ the azimuthal component of $\mathbf J$. The sense of circulation should therefore reverse wherever the radial slope of the density changes sign. Indeed, the minimum and maximum of the density in this plane occur at 0.90 and 1.88~bohr, respectively. Figure~\ref{fig:bond} tests the approximation along the bond.

\begin{figure*}[tbp]
    \centering
    \includegraphics{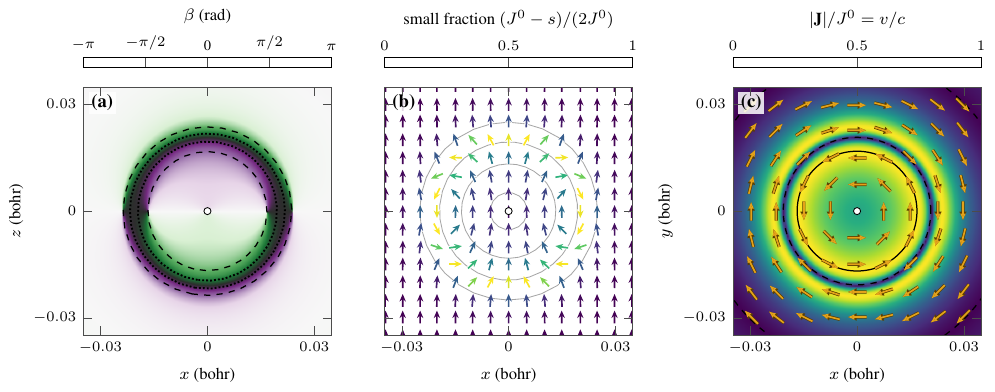}
    \caption{The Hg $2s$-like orbital of HgH$^{77+}$ at MW5, with Hg at the origin and the bond along $z$. (a) Yvon--Takabayasi angle $\beta$ in the $xz$ plane. Dashed contours indicate $s=0$ and the dotted contour a small-component fraction of 0.9. (b) Direction of $\mathbf K$ coloured by the small-component fraction. Near the equator, the spin turns against the quantisation axis between the two $s=0$ contours. (c) Normalised current magnitude in the $xy$ plane and direction of circulation (gold arrows). The solid circle marks the inner near-null region and the dashed curves indicate changes in the sense of circulation.}
    \label{fig:core}
\end{figure*}

\paragraph{Behaviour at large-component nodes.}
For the Hg $2s$-like orbital of HgH$^{77+}$, even the direction of the spin density changes appreciably (Fig.~\ref{fig:core}). To understand why, let us first consider an $s_{1/2}$ spinor in a central field. Write $P$ and $Q$ for the real large- and small-component amplitudes, including the common spatial normalisation factor, so that $J^0=P^2+Q^2$ and $s=P^2-Q^2$. The large component has spin along $\hat{\mathbf z}$. The small component contains the additional action of $\boldsymbol\sigma\cdot\hat{\mathbf n}$, where $\hat{\mathbf n}=\mathbf r/r$ is the radial direction.

In the algebra of the space--time split, this has a particularly simple geometrical interpretation. The direction $\hat{\mathbf z}$ is turned through $\pi$ about $\hat{\mathbf n}$. Adding the two contributions gives
\begin{align}
    \mathbf K&=P^2\hat{\mathbf z}
        +Q^2\hat{\mathbf n}\hat{\mathbf z}\hat{\mathbf n}
        \nonumber\\
        &=s\hat{\mathbf z}+(J^0-s)
            (\hat{\mathbf n}\cdot\hat{\mathbf z})\hat{\mathbf n}.
    \label{eq:cov_Ktexture}
\end{align}
Along the axis this rotation leaves the spin direction unchanged. In the equatorial plane it reverses it, so that $\mathbf K=s\hat{\mathbf z}$. We can therefore predict where to look for the reversal in the molecular orbital. It should occur around the node of the large component, in the equatorial region where the small component becomes the larger of the two.

The two $s=0$ contours lie at approximately 0.017 and 0.024~bohr, on either side of the large-component minimum near 0.0207~bohr. On the equatorial cut the small-component fraction reaches 0.9998. The spin density points along $-z$ in this region, although the representative still has $\langle\hat j_z\rangle=+1/2$. The distinction between the local spin density and the angular momentum of the orbital is particularly apparent here.

\begin{figure*}[tbp]
    \centering
    \includegraphics[width=\linewidth]{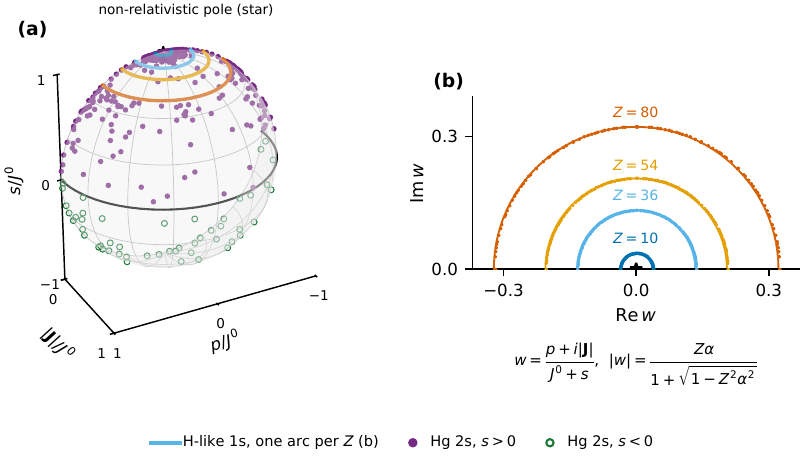}
    \caption{(a) Normalised bilinears $(p,|\mathbf J|,s)/J^0$ for H-like $1s$ orbitals and for the Hg $2s$-like orbital of HgH$^{77+}$. The latter crosses the equator $s=0$ on either side of the large-component minimum (purple, $s>0$, and green, $s<0$). (b) Stereographic images of the $1s$ arcs. The projected radius is $|Q/P|$. The Supporting Information gives a descriptor of the departure from the hydrogenic radius (Fig.~\ref{fig:sigma}).}
    \label{fig:sphere}
\end{figure*}

\paragraph{The Fierz sphere.}
We can follow the same change without choosing a particular radial cut. Dividing the first Fierz identity in Eq.~\eqref{eq:hestenes_fierz} by $(J^0)^2$ gives
\begin{eqfit}
   \left(\frac{s}{J^0}\right)^2+
   \left(\frac{p}{J^0}\right)^2+
   \left(\frac{|\mathbf J|}{J^0}\right)^2=1 .
   \label{eq:fierz_sphere}
\end{eqfit}
Each point in space with non-zero density thus gives a point on a unit sphere. We call this the Fierz sphere. Since we retain only the magnitude of the spatial current, the points occupy one hemisphere. The directions of the spin and current are still needed to recover the corresponding frame vectors. Figure~\ref{fig:sphere}a shows the samples of two kinds of orbitals on this hemisphere. The $1s$ orbitals of the H-like ions lie on a single arc for each $Z$, which moves away from the non-relativistic pole $s/J^0=1$ as $Z$ grows. The Hg $2s$-like orbital of HgH$^{77+}$ instead starts near the pole, crosses the equator $s=0$, and comes back across it on the other side of the large-component minimum.

Let $\theta$ be the polar angle measured from $s/J^0=1$. For a Dirac spinor with large and small two-spinors $\psi_L$ and $\psi_S$, stereographic projection from the opposite pole gives
\begin{eqfit}
   \begin{gathered}
   w=\frac{p+I|\mathbf J|}{J^0+s},\\
   |w|=\tan\frac{\theta}{2}
   =\sqrt{\frac{J^0-s}{J^0+s}}
   =\frac{\lVert\psi_S\rVert}{\lVert\psi_L\rVert}.
   \end{gathered}
   \label{eq:fierz_stereo}
\end{eqfit}
Here $I$ is the ordinary imaginary unit. In Fig.~\ref{fig:sphere}b the $1s$ arcs of panel~a become concentric semicircles, one for each $Z$, and the radius of each is the local ratio of the two components. Figures~\ref{fig:flat} and~\ref{fig:stereo} of the Supporting Information illustrate the projection in more detail. The projected radius is the local ratio of the magnitudes of the two components. The Yvon--Takabayasi angle $\beta=\operatorname{atan2}(p,s)$, on the other hand, depends also on their relative orientation and phase. For a central $s_{1/2}$ state, $|p|=2|PQ\cos\vartheta|$, where $\vartheta$ is the spatial polar angle. Thus $|\beta|=\theta$ on the axis, whereas $p$ vanishes in the equatorial plane.

For the hydrogenic $1s$ spinor of a point nucleus, $|Q/P|$ is constant. The image of the entire orbital is then a semicircle of transverse radius $Z\alpha$ on the sphere, where $\alpha=1/c$ is the fine-structure constant in atomic units. Its stereographic image has radius $Z\alpha/(1+\sqrt{1-Z^2\alpha^2})$. For the Hg $2s$-like orbital we instead cross the equator twice as we pass through the region in which the small component dominates. In the central-field limit the large-component node itself maps to the south pole, between the two crossings.

Finally, at a point where $s=p=0$ but $J^0\ne0$, Eq.~\eqref{eq:fierz_sphere} implies $|\mathbf J|=J^0$. The current is then lightlike and the local rest frame is undefined. Near the inner crossing in Fig.~\ref{fig:core}c we find a maximum of $|\mathbf J|/J^0=0.9997$. The molecular calculation thus comes very close to this limit. The value refers to a bilinear of the orbital and does not establish an exact zero of both scalars on the sampled grid.

\section{Discussion}\label{sec:discussion}

All four representations contain the same amount of information at a point. It is only when we ask how much information we need \emph{in a neighbourhood of that point} that the distinction between them becomes relevant. With four complex trees we are free to represent one component on a much coarser grid than the others. With one multivector tree we give up this freedom, but we can decide whether to refine a region by looking at the orbital as a whole.

Both sides of this compromise are visible in the atomic calculations. A component which vanishes by symmetry costs almost nothing to store in 4c. Yet, as the example of Ar$^{17+}$ shows, resolving a small numerical contribution to that same component can be expensive. The joint norm in Eq.~\eqref{eq:joint_detail} also explains why we expect the two single-tree embeddings to behave so similarly. Although the complex structure acts quite differently in the two algebras, it is the same eight-dimensional norm that enters the refinement of the orbital.

The comparison with 2q helps us distinguish two uses of the algebra. In the one-electron calculations, grouping the components in pairs generally costs more time than keeping four complex trees. For four electrons the same grouping gives us access to both exchange densities through a single quaternionic overlap. In Kr$^{32+}$ most of the time saved by 1H in the Poisson stage is already saved by 2q. This suggests a practical development for the standard \compfunc{} approach itself. One could retain independent grids for the four spinor components and construct a common quaternionic tree only for the interpair density.

The measured ratios refer to the implementations compared here. The reference uses the general-purpose operations of \mrcpp{}, while the multivector drivers combine several operations in the same traversal. They also differ in how they construct Kramers partners and handle the occupied subspace. The timings include these differences. In particular, the measurements localise a substantial saving to the Poisson stage, but do not establish which intermediate operation produces the larger complex potential trees. Similarly, the lower peak memory is an observation about the complete calculation. It cannot be inferred from the number of trees per orbital.

Our tests cover one-electron states and closed shells with up to four electrons, restricted to atomic $s$ and molecular $\sigma$ orbitals. A different balance between the cost of independent and shared grids is to be expected when all four components are appreciable in different regions of space. The comparison uses one machine, one thread count and one polynomial order. The present multivector implementation does not support MPI. We have compared the many-electron energies with the standard 4c driver. An independent atomic calculation, for instance with GRASP2018~\cite{FroeseFischer2019GRASP} and a matched nuclear model, would address their absolute accuracy.

There is a further distinction between 1B and 1H which a timing alone would hardly reveal. In 1H the same operation which takes the reference time direction into the current takes a reference spin direction into the axial vector~\cite{Hestenes1975,Doran1996,DoranLasenby2003}. All these quantities are accessible from the complex spinor as well~\cite{Lounesto2001}. The advantage of the geometrical description is particularly clear in Eq.~\eqref{eq:cov_Ktexture}. Once we recognise the action of the radial unit vector on the spin, we can predict where the spin density will turn over simply by comparing the magnitudes of the large and small components. The multivector implementation allows us to follow this prediction back to the adaptive functions on which we performed the calculation.

\section{Conclusions}\label{sec:conclusions}

We have extended \mrcpp{} to represent a Dirac orbital on two quaternionic trees (2q) or on one multivector-valued tree, using either a biquaternionic (1B) or a Dirac--Hestenes (1H) embedding. Wherever the standard four-complex-tree driver (4c) converges, all three alternatives reproduce its energies within the requested precision, and the single-tree drivers converge in every such case.

For the systems studied here, the single-tree drivers take on average about half the time of 4c and use about a third of its peak memory. The time saving is smaller (about 1.35 times) when we exclude the cases in which the 4c grids grow strongly, and it is mainly found in the many-electron systems, where the quaternionic pair density keeps the Poisson stage cheap. For one-electron ions it is marginal. The 2q driver shares the memory saving, but its time gain is smaller and appears in fewer than half of the comparisons. The converged orbitals are not smaller on a single tree, so the lower memory comes from the rest of the calculation. These trends refer to $s$ and $\sigma$ orbitals with up to four electrons, one machine and one polynomial order.

Finally, the spinor which we propagate is itself a geometrical object. In LiH we could relate two reversals of the current to the variation of the density while the spin remained almost parallel to the bond. In HgH$^{77+}$ we could follow the reversal of the spin density itself near a node of the large component. Both observations follow from the same converged eight-component field.

\section*{Data Availability}
The benchmark programs, analysis scripts, per-run records, sampled covariant maps and associated inputs are available from the authors and will be deposited in a public repository at publication.

\section*{Supporting Information}
Computational settings, Kramers symmetry and convergence criteria, benchmark tables, component-resolved measurements, signed permutations, tests of the multivector operations and supplementary maps of the bilinear covariants.

\begin{acknowledgments}
The author warmly thanks Prof. Luca Frediani for his contributions to the development of the multiwavelet computational infrastructure, his scientific curiosity, and the intellectual freedom to explore ideas beyond the conventional formulations of electronic structure theory. The author also gratefully acknowledges Prof. Frediani's role in securing funding for this research and the financial support of the Research Council of Norway through its Centres of Excellence scheme (grant no. 262695) and the FRIPRO project ReMRChem (grant no. 324590).
\end{acknowledgments}

\paragraph{Use of generative AI.}
Claude Code (Anthropic) assisted with the implementation and debugging of the code and provided an initial draft of the implementation details, which the author subsequently revised. ChatGPT (OpenAI) assisted with revising the text and structure of the manuscript and Supporting Information, including the exposition of the spinor algebra and numerical results, and with checking consistency against the implementation, benchmark records and references.

\nocite{VisscherDyall1997,Breit1928,Karshenboim2005}

\clearpage
\onecolumn
\clearpage
\begingroup
\renewcommand{\thetable}{S\arabic{table}}
\renewcommand{\thefigure}{S\arabic{figure}}
\renewcommand{\theequation}{S\arabic{equation}}
\renewcommand{\theHequation}{S\arabic{equation}}
\renewcommand{\theHtable}{S\arabic{table}}
\renewcommand{\theHfigure}{S\arabic{figure}}
\setcounter{table}{0}
\setcounter{figure}{0}
\setcounter{equation}{0}

\section*{Supporting Information}

\subsection*{Computational settings and initial guess}

We used a development build of \mrcpp{} based on commit \texttt{a735501}, including local changes (benchmark build \texttt{7314c377}). The calculations were run on an Apple M4 workstation with 10 cores and 32~GB of memory under macOS 27.2, using Apple clang 21 with \texttt{-O3 -march=native} and four OpenMP threads. Table~\ref{tab:settings} gives the common numerical parameters. The maximum tree depth was 25. The deepest level actually reached was not recorded for each calculation.

\begin{table}[!htbp]
    \caption{Settings shared by all four representations.}
    \label{tab:settings}
    \small
    \begin{tabular}{@{}lp{0.70\linewidth}@{}}
        \toprule
        item & setting \\
        \midrule
        Hamiltonian & Dirac--Coulomb, $c=137.035999084$~a.u., Gaussian nuclei, no Breit or quantum-electrodynamics (QED) terms \\
        Wave function & one propagated representative per occupied Kramers pair for closed shells, one orbital for H-like ions \\
        Basis & interpolating multiwavelets of order $k=7$, box $[-16,16]^3$~bohr \\
        Precision & MW3, MW4, MW5 ($\epsilon=10^{-3}$, $10^{-4}$, $10^{-5}$), and MW6 for H, for projections, products, operators and grids \\
        Initial guess & analytic, large component only, L\"owdin orthonormalisation \\
        Convergence & relative energy changes below $0.01\,\epsilon$ and orbital update below $10\,\epsilon$ for two consecutive iterations, with a minimum of four and a maximum of 60 iterations \\
        Acceleration & none \\
        Repeats & three repeats per matched comparison, using medians \\
        \bottomrule
    \end{tabular}
\end{table}

Only the first large-component amplitude is populated initially. With $r$ measured from the indicated nucleus, the two trial shapes are
\begin{equation}
   f_\zeta(r)=\sqrt{\zeta^3/\pi}\,e^{-\zeta r},\qquad
   g_\zeta(r)=(1-\zeta r)f_\zeta(r).
\end{equation}
For the H-like and He-like ions we use $f_Z$ and $f_{Z-0.3}$, respectively. For Be-like ions we supplement $f_{Z-0.3}$ by $g_{(Z-2.05)/2}$. In LiH the two guesses are $f_{2.7}$ on Li and the sum of $f_{0.7}$ on Li and $0.5f_1$ on H. For HgH$^{77+}$ we use the Be-like shapes on Hg and add $0.3f_1$ on H to the second. The same functions are embedded in each representation and orthonormalised before the first iteration.

\paragraph{Occupied subspace.}
The reference driver (\texttt{b4c\_cf}) builds the partner of each representative by complex conjugation, sign changes and reordering of the component trees. It uses the full set of representatives and partners in the Gram matrix for symmetric L\"owdin orthonormalisation and the real representative block of the Fock matrix for the orbital rotation. The single-tree driver (\texttt{b\_mv2\_belike}) uses the expanded Kramers basis for both matrices and applies the partner operations without storing partner trees. The 2q driver (\texttt{b\_qq\_gen}) uses the scalar parts of the quaternionic overlaps in the Gram and Fock matrices. The real reductions exploit the symmetry and initial orbitals of the atomic $s$ and axial $\sigma$ states considered here.

\paragraph{Iteration and stopping test.}
Writing $e_i=E_i-mc^2$ for the orbital energy with the rest energy removed, the energy used in constructing the bound-state update is $mc^2+\min(e_i,-0.1~\mathrm{Ha})$. This keeps the Helmholtz parameter real when the trial orbital energy lies above the positive-energy continuum threshold. The reported energies are evaluated before this safeguard. The update is normalised, cropped and orthonormalised. In 4c, 1B and 1H we measure the part of each new representative $u_i'$ outside the previous span of representatives $u_j$ and partners,
\begin{equation}
  d=\max_i\sqrt{\max\!\left(0,\,1-\sum_j
    \left[|\langle u_j|u_i'\rangle|^2+
          |\langle\hat{\mathcal T}u_j|u_i'\rangle|^2\right]\right)}.
\end{equation}
In 2q the sum uses the squared scalar overlaps of the representatives. All drivers test $d<10\epsilon$ and the relative changes of all orbital energies and, for more than one electron, the electronic total energy. The energy changes are measured relative to the magnitude of the current rest-subtracted value. For one electron the additional Kramers direction in the overlap test does not imply a second occupied state.

\subsection*{Benchmark protocol}

For each system and precision the timing comparison uses three converged repeats for each of the two implementations involved. Where 4c did not converge we report the outcome separately. In particular, the converged Be runs at MW5 in 1B and 1H were performed once and are excluded from the ratios. We take the median for each implementation before forming a ratio. The converged repeats agree in printed energies, iteration counts and stored sizes. The time spread is given in Table~\ref{tab:si_noise}.

The wall time includes setup. The time per iteration is the full wall time divided by the iteration count. Peak memory is the peak resident memory of the process. Net memory subtracts the resident memory at the end of setup. Stored size counts the nodes of the converged representatives only, with the size per node appropriate to the coefficient type. This convention permits a comparison of the orbital representations even when a driver constructs additional partner trees during the iteration.

\begin{table}[!htbp]
    \caption{Spread of the time to convergence between the three repeats of a case, $(\max-\min)/\mathrm{median}$, over the cases with three converged repeats.}
    \label{tab:si_noise}
    \centering
    \small
\begin{tabular}{@{}l c ccc@{}}
\toprule
representation & cases & median & 90th pct. & max \\
\midrule
4c & 53 & 1.9\% & 6.6\% & 11.9\% \\
2q & 51 & 2.1\% & 7.6\% & 12.6\% \\
1B & 53 & 1.7\% & 6.9\% & 13.6\% \\
1H & 53 & 1.9\% & 6.2\% & 18.3\% \\
\bottomrule
\end{tabular}

\end{table}

\paragraph{Reference driver.}
We also compared the \compfunc{} implementation with an earlier driver which manipulates four complex trees directly (Table~\ref{tab:si_second4c}). The standard \compfunc{} driver was faster on average at each of the three precisions. Its public operations were used throughout the comparison, supplemented by component-wise operations where no direct spinor operation was available. The benchmark driver supplies a local definition of the declared move constructor using the copy constructor.

\begin{table}[!htbp]
    \caption{Second four-complex-tree implementation against the 4c reference: largest energy difference in units of the requested precision, and geometric means of the ratios reference/second implementation for time to convergence $T$, peak memory $M$ and stored size $S$ (a ratio below one means the reference is faster or smaller). Cases in which the second implementation did not converge, or converged to a wrong state (Be at MW3), are excluded.}
    \label{tab:si_second4c}
    \centering
    \small
\begin{tabular}{@{}l c c c c c@{}}
\toprule
$\epsilon$ & cases & $\max|\Delta E|/(\epsilon|E|)$ & $T$ & $M$ & $S$ \\
\midrule
$10^{-3}$ & 14 & 0.079 & 0.80 & 1.03 & 0.98 \\
$10^{-4}$ & 17 & 0.006 & 0.64 & 0.70 & 0.83 \\
$10^{-5}$ & 16 & 0.042 & 0.67 & 0.83 & 0.72 \\
\bottomrule
\end{tabular}

\end{table}

\begin{table}[!htbp]
    \caption{Calculations that failed to converge and their termination conditions.}
    \label{tab:si_nonconverged}
    \centering
    \small
\begin{tabular}{@{}l r l l l@{}}
\toprule
system & $Z$ & $\epsilon$ & representation & outcome \\
\midrule
Be-like & 4 & $10^{-3}$ & 4c, 1B, 1H & iteration limit (60) \\
Be-like & 4 & $10^{-3}$ & 2q & diverged \\
Be-like & 4 & $10^{-5}$ & 4c & iteration limit; energy within $1.6\cdot10^{-6}$~Ha of 1B/1H \\
Be-like & 4 & $10^{-5}$ & 2q & diverged \\
Be-like & 80 & $10^{-3}$ & 2q & iteration limit; limit cycle \\
HgH$^{77+}$ & 80 & $10^{-3}$ & 2q & iteration limit; 7-iteration limit cycle \\
\bottomrule
\end{tabular}

\end{table}

\subsection*{Nuclear model}

\noindent
All nuclei are Gaussian charge distributions, $\rho(r)=Z\,(\zeta/\pi)^{3/2}\exp(-\zeta r^2)$, whose nuclear attraction is $V(r)=-Z\,\mathrm{erf}(\sqrt\zeta\,r)/r$ (with the limit $-2Z\sqrt{\zeta/\pi}$ at $r=0$). The exponent follows from the root-mean-square radius, $\langle r^2\rangle=3/(2\zeta)$, for which we use the approximate moment of a Fermi distribution of half-density radius $c_{1/2}$ and skin thickness $t=2.3$~fm. With $a=t/(4\ln3)$ we use the prescription~\cite{VisscherDyall1997}
\begin{equation}
    \langle r^2\rangle=\tfrac35\,c_{1/2}^2+\tfrac75\,\pi^2a^2,\qquad \zeta=\frac{3}{2\langle r^2\rangle},
\end{equation}
where $a=9.8906\times10^{-6}$~bohr ($0.5234$~fm) is fixed by $t$. Lengths in femtometres are converted with $1~\mathrm{fm}=1.8897261246\times10^{-5}$~bohr. The half-density radii $c_{1/2}$ of Table~\ref{tab:si_nuclear} are the values used in the code, with all the digits given; $\langle r^2\rangle^{1/2}$ and $\zeta$ are derived from them with the formulas above. The same table and the same potential are used by every representation and by the radial Dirac reference.
For lithium, for which no half-density radius was specified, the root-mean-square radius is set directly to 2.444~fm, an assumed input for $^7$Li, and $\zeta=3/(2\langle r^2\rangle)$. For H, including the proton in both molecules, the $Z=1$ prescription gives an rms radius of 2.0196~fm. This is a numerical model parameter. For atomic H the radial reference and the point-nucleus energy differ by approximately $10^{-9}$~Ha.

\begin{table}[!htbp]
    \caption{Parameters of the Gaussian nuclear charge distributions.}
    \label{tab:si_nuclear}
    \centering
    \small
    \setlength{\tabcolsep}{4pt}
    \begin{tabular}{rlrrrr}
\toprule
$Z$ & element & $c_{1/2}$ (bohr) & $c_{1/2}$ (fm) & $\langle r^2\rangle^{1/2}$ (fm) & $\zeta$ (bohr$^{-2}$) \\
\midrule
1 & H & $1.3223400000\times10^{-5}$ & 0.699752 & 2.019621 & $1.02980246\times10^{9}$ \\
2 & He & $2.6317156849\times10^{-5}$ & 1.392644 & 2.224579 & $8.48785616\times10^{8}$ \\
4 & Be & $3.0335594105\times10^{-5}$ & 1.605291 & 2.308950 & $7.87887949\times10^{8}$ \\
10 & Ne & $5.5890694198\times10^{-5}$ & 2.957608 & 3.005585 & $4.64981200\times10^{8}$ \\
18 & Ar & $6.8839459598\times10^{-5}$ & 3.642827 & 3.427417 & $3.57568724\times10^{8}$ \\
36 & Kr & $9.1668391309\times10^{-5}$ & 4.850882 & 4.231278 & $2.34612126\times10^{8}$ \\
54 & Xe & $1.0776168501\times10^{-4}$ & 5.702503 & 4.826614 & $1.80305289\times10^{8}$ \\
80 & Hg & $1.2433249384\times10^{-4}$ & 6.579392 & 5.455100 & $1.41152339\times10^{8}$ \\
3 & Li & --- & --- & 2.444000 & $7.03219851\times10^{8}$ \\
\bottomrule
\end{tabular}

\end{table}

\subsection*{Agreement, accuracy and convergence}

For the H-like ions we computed the radial Dirac eigenvalue $E_{\mathrm{ref}}$ by shooting with Runge--Kutta integration and bisection, using the same Gaussian nucleus. Table~\ref{tab:si_hlike_ref} gives signed errors relative to this numerical reference. The largest absolute value in these units, 17.72, occurs for H at MW3. An error in units of $\epsilon$ can remain nearly constant even when the absolute error decreases. For Hg$^{79+}$ the absolute 4c error falls from approximately 3.65~Ha at MW4 to 0.35~Ha at MW5, corresponding to $10.33$ and $10.00$ units of the requested precision. These data do not by themselves establish a limiting discretisation error.

For comparison, the largest absolute 1H--4c difference at MW5 is about 0.086~Ha for Hg$^{76+}$. The small relative differences between representations for heavy systems should therefore be interpreted in light of the large total binding energies. Tables~\ref{tab:agreement} and~\ref{tab:si_energies} give the comparisons by system and by precision.

\begin{table}[!htbp]
    \caption{Error of the 1s orbital energy of H-like ions against the radial reference, in units of the requested precision, for all representations (medians over three repeats).}
    \label{tab:si_hlike_ref}
    \centering
    \small
\begin{tabular}{@{}r l r cccc@{}}
\toprule
$Z$ & $\epsilon$ & $E_{\mathrm{ref}}$ (Ha) & \multicolumn{4}{c}{$(E-E_{\mathrm{ref}})/(\epsilon|E_{\mathrm{ref}}|)$} \\
 & & & 4c & 2q & 1B & 1H \\
\midrule
1 & $10^{-3}$ & -0.500007 & -17.72 & -17.72 & -17.72 & -17.72 \\
1 & $10^{-4}$ & -0.500007 & -2.59 & -2.59 & -2.59 & -2.59 \\
1 & $10^{-5}$ & -0.500007 & -1.47 & -1.47 & -1.47 & -1.47 \\
1 & $10^{-6}$ & -0.500007 & +2.89 & +2.89 & +2.89 & +2.89 \\
10 & $10^{-3}$ & -50.066720 & -4.30 & -4.30 & -4.23 & -4.23 \\
10 & $10^{-4}$ & -50.066720 & -1.20 & -1.20 & -1.15 & -1.15 \\
10 & $10^{-5}$ & -50.066720 & +0.10 & +0.10 & +0.11 & +0.11 \\
18 & $10^{-3}$ & -162.704526 & -3.52 & -3.53 & -3.36 & -3.36 \\
18 & $10^{-4}$ & -162.704526 & -0.61 & -0.61 & -0.48 & -0.48 \\
18 & $10^{-5}$ & -162.704526 & -0.22 & -0.21 & -0.22 & -0.22 \\
36 & $10^{-3}$ & -659.572426 & -0.51 & -0.50 & -0.47 & -0.47 \\
36 & $10^{-4}$ & -659.572426 & -1.25 & -1.25 & -0.72 & -0.72 \\
36 & $10^{-5}$ & -659.572426 & +4.53 & +4.56 & +4.63 & +4.63 \\
54 & $10^{-3}$ & -1519.355100 & -0.25 & -0.23 & -0.26 & -0.26 \\
54 & $10^{-4}$ & -1519.355100 & +0.44 & +0.45 & +0.99 & +0.99 \\
54 & $10^{-5}$ & -1519.355100 & +12.32 & +12.30 & +12.47 & +12.47 \\
80 & $10^{-3}$ & -3530.205922 & +0.04 & +0.09 & +0.32 & +0.32 \\
80 & $10^{-4}$ & -3530.205922 & +10.33 & +10.45 & +10.23 & +10.23 \\
80 & $10^{-5}$ & -3530.205922 & +10.00 & +10.24 & +10.58 & +10.58 \\
\bottomrule
\end{tabular}

\end{table}

\begin{table}[!htbp]
    \caption{Agreement with 4c. Largest $\delta=|E-E_{\mathrm{4c}}|/(\epsilon|E_{\mathrm{4c}}|)$ over the converged cases of each system, and difference in the number of SCF iterations of 1H with respect to 4c (median and range; 1B is identical).}
    \label{tab:agreement}
    \small
\begin{tabular}{@{}l c ccc c@{}}
\toprule
system & cases & \multicolumn{3}{c}{$\max |E-E_{\mathrm{4c}}|/(\epsilon|E_{\mathrm{4c}}|)$} & $\Delta n_{\mathrm{it}}$ (1H) \\
 & & 2q & 1B & 1H & median (range) \\
\midrule
H-like & 19 & 0.24 & 0.57 & 0.57 & +0 (-1, +4) \\
He-like & 18 & 0.12 & 0.52 & 0.52 & +0 (-1, +2) \\
Be-like & 10 & 0.17 & 0.99 & 0.99 & +0 (-10, +1) \\
LiH & 3 & 0.00 & 0.01 & 0.01 & +0 (+0, +0) \\
HgH$^{77+}$ & 3 & 0.11 & 0.90 & 0.90 & -2 (-5, +0) \\
\bottomrule
\end{tabular}

\end{table}
\begingroup\footnotesize\setlength{\tabcolsep}{4pt}
\begin{longtable}{@{}l r l r rrr@{}}
\caption{Total energy of 4c (orbital energy for H-like ions; rest energy subtracted; Hartree) and signed difference of each representation, $(E-E_{\mathrm{4c}})/(\epsilon|E_{\mathrm{4c}}|)$. Medians over the converged repeats (energies are bit-identical between repeats). nc: not converged.}\label{tab:si_energies}\\
\toprule
system & $Z$ & $\epsilon$ & $E_{\mathrm{4c}}$ & 2q & 1B & 1H \\
\midrule
\endfirsthead
\toprule
system & $Z$ & $\epsilon$ & $E_{\mathrm{4c}}$ & 2q & 1B & 1H \\
\midrule
\endhead
\bottomrule
\endfoot
H-like & 1 & $10^{-3}$ & -0.508865 & -0.000 & +0.002 & +0.002 \\
H-like & 1 & $10^{-4}$ & -0.500136 & -0.000 & +0.001 & +0.001 \\
H-like & 1 & $10^{-5}$ & -0.500014 & +0.000 & +0.000 & +0.000 \\
H-like & 1 & $10^{-6}$ & -0.500005 & +0.000 & +0.002 & +0.002 \\
H-like & 10 & $10^{-3}$ & -50.281758 & -0.000 & +0.068 & +0.068 \\
H-like & 10 & $10^{-4}$ & -50.072708 & +0.000 & +0.048 & +0.048 \\
H-like & 10 & $10^{-5}$ & -50.066669 & +0.003 & +0.005 & +0.005 \\
H-like & 18 & $10^{-3}$ & -163.277789 & -0.005 & +0.167 & +0.167 \\
H-like & 18 & $10^{-4}$ & -162.714484 & +0.002 & +0.130 & +0.130 \\
H-like & 18 & $10^{-5}$ & -162.704885 & +0.008 & +0.005 & +0.005 \\
H-like & 36 & $10^{-3}$ & -659.906843 & +0.009 & +0.033 & +0.033 \\
H-like & 36 & $10^{-4}$ & -659.655097 & -0.000 & +0.533 & +0.533 \\
H-like & 36 & $10^{-5}$ & -659.542525 & +0.028 & +0.092 & +0.092 \\
H-like & 54 & $10^{-3}$ & -1519.742196 & +0.024 & -0.007 & -0.007 \\
H-like & 54 & $10^{-4}$ & -1519.288093 & +0.010 & +0.551 & +0.551 \\
H-like & 54 & $10^{-5}$ & -1519.167915 & -0.023 & +0.152 & +0.152 \\
H-like & 80 & $10^{-3}$ & -3530.074468 & +0.058 & +0.284 & +0.284 \\
H-like & 80 & $10^{-4}$ & -3526.558246 & +0.121 & -0.102 & -0.102 \\
H-like & 80 & $10^{-5}$ & -3529.852739 & +0.236 & +0.573 & +0.573 \\
He-like & 2 & $10^{-3}$ & -2.911927 & +0.000 & +0.007 & +0.007 \\
He-like & 2 & $10^{-4}$ & -2.862590 & -0.000 & +0.005 & +0.005 \\
He-like & 2 & $10^{-5}$ & -2.861799 & +0.000 & +0.003 & +0.003 \\
He-like & 10 & $10^{-3}$ & -94.390757 & +0.000 & +0.067 & +0.067 \\
He-like & 10 & $10^{-4}$ & -93.993846 & +0.000 & +0.048 & +0.048 \\
He-like & 10 & $10^{-5}$ & -93.983396 & -0.000 & +0.002 & +0.002 \\
He-like & 18 & $10^{-3}$ & -315.293570 & -0.004 & +0.165 & +0.165 \\
He-like & 18 & $10^{-4}$ & -314.225536 & +0.002 & +0.130 & +0.130 \\
He-like & 18 & $10^{-5}$ & -314.196481 & +0.009 & +0.082 & +0.082 \\
He-like & 36 & $10^{-3}$ & -1296.735868 & +0.011 & -0.018 & -0.018 \\
He-like & 36 & $10^{-4}$ & -1296.331365 & -0.002 & +0.516 & +0.516 \\
He-like & 36 & $10^{-5}$ & -1296.093434 & +0.019 & +0.160 & +0.160 \\
He-like & 54 & $10^{-3}$ & -3003.521150 & +0.022 & -0.043 & -0.043 \\
He-like & 54 & $10^{-4}$ & -3002.867556 & +0.014 & +0.383 & +0.383 \\
He-like & 54 & $10^{-5}$ & -3002.569732 & -0.018 & +0.119 & +0.119 \\
He-like & 80 & $10^{-3}$ & -7002.402938 & +0.060 & +0.343 & +0.343 \\
He-like & 80 & $10^{-4}$ & -6995.374126 & +0.118 & -0.129 & -0.129 \\
He-like & 80 & $10^{-5}$ & -7001.841558 & +0.067 & -0.144 & -0.144 \\
Be-like & 4 & $10^{-3}$ & nc & nc & nc & nc \\
Be-like & 4 & $10^{-4}$ & -14.580468 & +0.000 & +0.020 & +0.020 \\
Be-like & 4 & $10^{-5}$ & nc & nc & conv. & conv. \\
Be-like & 10 & $10^{-3}$ & -110.930772 & +0.002 & +0.092 & +0.092 \\
Be-like & 10 & $10^{-4}$ & -110.266010 & +0.000 & +0.055 & +0.055 \\
Be-like & 10 & $10^{-5}$ & -110.256670 & +0.003 & -0.055 & -0.055 \\
Be-like & 36 & $10^{-3}$ & -1594.408133 & +0.010 & +0.038 & +0.038 \\
Be-like & 36 & $10^{-4}$ & -1593.256297 & +0.003 & +0.414 & +0.414 \\
Be-like & 36 & $10^{-5}$ & -1592.972998 & +0.020 & +0.144 & +0.144 \\
Be-like & 80 & $10^{-3}$ & -8733.329793 & nc & +0.757 & +0.757 \\
Be-like & 80 & $10^{-4}$ & -8714.592665 & +0.172 & -0.032 & -0.032 \\
Be-like & 80 & $10^{-5}$ & -8721.455031 & +0.079 & +0.991 & +0.991 \\
LiH & 3 & $10^{-3}$ & -9.059970 & +0.000 & +0.004 & +0.004 \\
LiH & 3 & $10^{-4}$ & -8.983897 & +0.000 & +0.006 & +0.006 \\
LiH & 3 & $10^{-5}$ & -8.983053 & +0.000 & +0.004 & +0.004 \\
HgH$^{77+}$ & 80 & $10^{-3}$ & -8734.538254 & nc & +0.759 & +0.759 \\
HgH$^{77+}$ & 80 & $10^{-4}$ & -8715.735232 & +0.107 & -0.098 & -0.098 \\
HgH$^{77+}$ & 80 & $10^{-5}$ & -8722.643849 & -0.015 & +0.895 & +0.895 \\
\end{longtable}

\endgroup

\paragraph{Convergence profiles.}
Figure~\ref{fig:scf}a shows that the four energy profiles of a typical case lie on top of each other. For HgH$^{77+}$ at MW3 (Fig.~\ref{fig:scf}b), 4c jumps in the first iterations between two branches about seven times the requested precision apart, and 1B and 1H show one such jump; in the 2q run the jumps coincide with a change in the size of the grid near the nucleus, and 2q keeps returning to the lower branch until the iteration limit, while 4c, 1B and 1H settle after a few iterations.

\begin{figure*}[tbp]
    \centering
    \includegraphics[width=\linewidth]{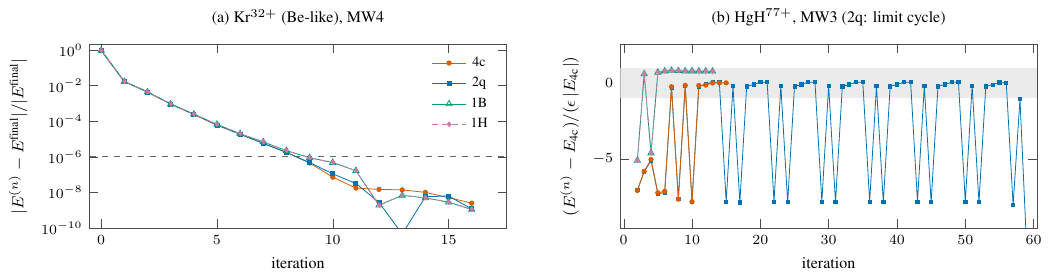}
    \caption{SCF profiles. (a) Relative change of the total energy with respect to its final value, Kr$^{32+}$ at MW4; the dashed line shows $0.01\,\epsilon$ for scale. The stopping test uses consecutive energies. (b) Total energy relative to the converged 4c value, in units of $\epsilon$, for HgH$^{77+}$ at MW3; the grey band extends from $-1$ to $+1$ in these units. 2q reaches the band several times but does not satisfy the stopping test within 60 iterations.}
    \label{fig:scf}
\end{figure*}

For 1H and 1B, five calculations differ from 4c by more than one iteration. At MW3 these are Hg$^{79+}$ ($+4$), Xe$^{52+}$ ($+2$), Hg$^{76+}$ ($-10$) and HgH$^{77+}$ ($-2$). At MW4, HgH$^{77+}$ takes five fewer iterations. In 2q, the Be runs at MW3 and MW5 trigger the divergence guard before the 60-iteration limit. This guard checks for non-finite values, updates exceeding 0.25 from iteration six onwards or node counts more than eight times the initial count.

\subsection*{Cost, grid growth and additional measurements}

\begin{figure*}[tbp]
    \centering
    \includegraphics[width=\linewidth]{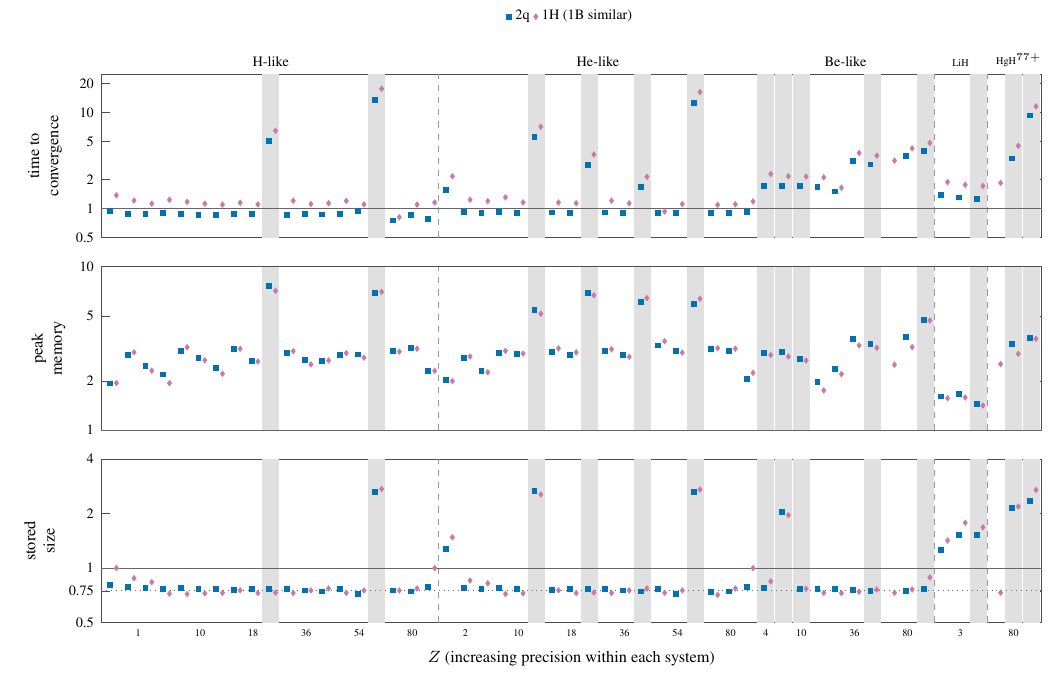}
    \caption{Ratio of the 4c cost to that of 2q and 1H for each matched case. From top to bottom, time to convergence, peak memory and stored size. The analogous 1B values are given in Table~\ref{tab:si_cells}. Grey bands mark the 14 cases with pronounced 4c grid growth. Missing 2q points denote failed calculations. The dotted line in the lower panel is the estimate $6/8$ for an atomic orbital with three non-zero complex components on comparable grids.}
    \label{fig:cost}
\end{figure*}

The 14 cases marked in Fig.~\ref{fig:cost} and Table~\ref{tab:si_cells} were identified from the orbital node counts during the iterations or, where the history was incomplete, from the final storage. In seven cases the trees shrink back before convergence. Table~\ref{tab:si_nodes} illustrates the distinction between transient and persistent growth. The averages excluding these cases describe a different subset of systems and precisions, particularly at MW5, where only seven of 17 cases remain.

\begin{table}[!htbp]
    \caption{Number of nodes, summed over all trees of all orbitals, at the first, the largest and the last SCF iteration (repeat 1).}
    \label{tab:si_nodes}
    \centering
    \small
\begin{tabular}{@{}l l r rrr@{}}
\toprule
case & & iterations & first & largest & last \\
\midrule
Kr$^{32+}$, MW4 & 4c & 18 & 4480 & 4480 & 4224 \\
 & 2q & 18 & 2912 & 2912 & 2784 \\
 & 1H & 18 & 1488 & 1488 & 1424 \\
\addlinespace
Ne$^{6+}$, MW4 (grid growth) & 4c & 18 & 3328 & 12224 & 3200 \\
 & 2q & 18 & 2144 & 2208 & 2080 \\
 & 1H & 18 & 1040 & 1104 & 1040 \\
\addlinespace
HgH$^{77+}$, MW4 (grid growth) & 4c & 19 & 4864 & 15808 & 14720 \\
 & 2q & 16 & 3168 & 3424 & 3424 \\
 & 1H & 14 & 1680 & 1680 & 1680 \\
\bottomrule
\end{tabular}

\end{table}

\paragraph{Component-resolved measurements.}
We recorded the node counts and squared norms of individual components in nine cases with pronounced growth and four without. In all nine the increase was concentrated in the second amplitude of the large two-spinor. For an atomic $s$ representative chosen along $+z$ this amplitude vanishes by symmetry. In the molecules it can be small but finite. We therefore distinguish these two situations when interpreting the extra nodes.

\paragraph{Selective change of the 4c refinement criterion.}
We performed a separate control on H at MW3, Ar$^{17+}$ at MW5, Ne$^{6+}$ at MW3 and Kr$^{32+}$ at MW4. In the reference driver, setting \texttt{E2\_WHOLE\_NORM=2} changes the treatment of a component $f_j$ only if
\begin{equation}
   \|f_j\|_2 < 0.1\,\epsilon\left(\sum_{k=1}^4\|f_k\|_2^2\right)^{1/2}.
\end{equation}
For the Helmholtz application, the test is applied to the source. The component with the largest input norm is convolved first, and its output norm sets the absolute tolerance scale for the selected components. For cropping, the test is repeated on the normalised orbital and the absolute tolerance is set to $\epsilon$ times the whole-orbital norm. Other components retain their own relative tolerances. The Poisson operations are unchanged.

\begin{table}[htbp]
\centering
\caption{Additional instrumented runs, one per setting. Times are in seconds. The last column gives the absolute change in the 4c energy relative to the magnitude of the default value. These timings are independent of the three-repeat medians.}
\label{tab:control}
\small
\begin{tabular}{lrrrr}
\toprule
System & Default 4c & Selective 4c & 1H & Relative change\\
\midrule
Ar$^{17+}$, MW5 & 718.03 & 121.71 & 110.60 & $<10^{-12}$\\
Ne$^{6+}$, MW3 & 200.66 & 139.74 & 94.36 & $1.7\times10^{-6}$\\
\bottomrule
\end{tabular}
\end{table}

In the two cases with growth (Table~\ref{tab:control}) the affected tree stays at eight nodes. For Ar$^{17+}$ the peak number of orbital nodes falls from 8\,416 to 2\,336. The peak-memory ratio relative to 1H falls from 5.0 to 2.3 in this instrumented comparison and from 3.1 to 2.1 for Ne$^{6+}$. H and Kr$^{32+}$ showed no corresponding grid growth with either setting. The distinction is important. A physically small component may contribute appreciably to the kinetic energy through the factor $c$ multiplying its derivative. The selective test leaves the relative tolerances of resolved components unchanged.

\paragraph{Poisson stage.}
The stage timings in Fig.~\ref{fig:stages} refer to whole runs. In additional instrumented runs we counted the nodes of the interpair densities and the potentials, summing the trees of each category before taking its maximum over iterations. For Kr$^{32+}$ at MW4, the Poisson solves alone took about 688~s in 4c and 66~s in 1H. The selective change to the orbital refinement left the large 4c potential trees in this case essentially unchanged. The origin of the different grids for the pair densities and potentials remains to be isolated.

\paragraph{Cost ratios by system and precision.}
Table~\ref{tab:si_subsets} gives the geometric means of the time and peak-memory ratios by precision and by system. Table~\ref{tab:si_cells} gives the individual ratios.

\begin{table}[!htbp]
    \caption{Geometric means of the ratios 4c/representation of the time to convergence $T$ and of the peak memory $M$ by precision and by system, over all cases and excluding the cases with pronounced 4c grid growth. The number of cases refers to 1H.}
    \label{tab:si_subsets}
    \centering
    \footnotesize
    \setlength{\tabcolsep}{4pt}
\begin{tabular}{@{}l l c ccc ccc@{}}
\toprule
subset & & cases & \multicolumn{3}{c}{$T$} & \multicolumn{3}{c}{$M$} \\
 & & (1H) & 2q & 1B & 1H & 2q & 1B & 1H \\
\midrule
$10^{-3}$ & all & 17 & 1.03 & 1.42 & 1.41 & 2.71 & 2.70 & 2.70 \\
$10^{-3}$ & no growth & 16 & 0.99 & 1.38 & 1.37 & 2.69 & 2.70 & 2.70 \\
$10^{-4}$ & all & 18 & 1.22 & 1.57 & 1.56 & 2.89 & 2.80 & 2.80 \\
$10^{-4}$ & no growth & 15 & 1.09 & 1.40 & 1.39 & 2.87 & 2.80 & 2.80 \\
$10^{-5}$ & all & 17 & 2.36 & 3.06 & 3.05 & 3.53 & 3.46 & 3.46 \\
$10^{-5}$ & no growth & 7 & 0.96 & 1.26 & 1.26 & 2.29 & 2.23 & 2.23 \\
$10^{-6}$ & all & 1 & 0.90 & 1.24 & 1.23 & 2.19 & 1.94 & 1.94 \\
$10^{-6}$ & no growth & 1 & 0.90 & 1.24 & 1.23 & 2.19 & 1.94 & 1.94 \\
\midrule
H-like & all & 19 & 1.10 & 1.45 & 1.44 & 2.98 & 2.93 & 2.93 \\
H-like & no growth & 17 & 0.87 & 1.15 & 1.14 & 2.69 & 2.64 & 2.64 \\
He-like & all & 18 & 1.32 & 1.70 & 1.68 & 3.31 & 3.37 & 3.37 \\
He-like & no growth & 14 & 0.94 & 1.21 & 1.20 & 2.78 & 2.84 & 2.84 \\
Be-like & all & 10 & 2.28 & 2.83 & 2.83 & 3.07 & 2.83 & 2.83 \\
Be-like & no growth & 5 & 2.31 & 2.82 & 2.81 & 2.81 & 2.52 & 2.52 \\
LiH & all & 3 & 1.32 & 1.79 & 1.79 & 1.57 & 1.50 & 1.52 \\
LiH & no growth & 2 & 1.35 & 1.83 & 1.82 & 1.63 & 1.57 & 1.57 \\
HgH$^{77+}$ & all & 3 & 5.56 & 4.57 & 4.58 & 3.53 & 3.00 & 2.99 \\
HgH$^{77+}$ & no growth & 1 & -- & 1.85 & 1.85 & -- & 2.53 & 2.53 \\
\bottomrule
\end{tabular}

\end{table}

For Kr$^{32+}$ at MW4 the peak resident memory is approximately 7~GB for 4c and 2.4~GB for 1H, compared with 0.26 and 0.36~GB for the stored representatives. In the H calculation at MW3 the resident memory of 4c increases over the first three iterations even though the orbital trees remain similar in size. We did not measure the lifetimes of intermediate allocations.

\begingroup\footnotesize\setlength{\tabcolsep}{3pt}
\begin{longtable}{@{}l r l c rrr rrr rrr r@{}}
\caption{Ratios 4c/representation of the medians over the converged repeats for every case: time to convergence $T$, peak memory $M$ and stored size $S$, and the number of SCF iterations of 4c and the difference of each representation. A dagger marks the cases with grid growth, in which the 4c trees grow during the iterations. A dash marks a representation that did not converge (no ratio).}\label{tab:si_cells}\\
\toprule
system & $Z$ & $\epsilon$ & & \multicolumn{3}{c}{$T$} & \multicolumn{3}{c}{$M$} & \multicolumn{3}{c}{$S$} & $n_{\mathrm{it}}^{\mathrm{4c}}$ \\
 & & & & 2q & 1B & 1H & 2q & 1B & 1H & 2q & 1B & 1H & ($\Delta$ 2q/1B/1H) \\
\midrule
\endfirsthead
\toprule
system & $Z$ & $\epsilon$ & & \multicolumn{3}{c}{$T$} & \multicolumn{3}{c}{$M$} & \multicolumn{3}{c}{$S$} & $n_{\mathrm{it}}^{\mathrm{4c}}$ \\
\midrule
\endhead
\bottomrule
\endfoot
H-like & 1 & $10^{-3}$ &  & 0.94 & 1.38 & 1.37 & 1.93 & 1.94 & 1.94 & 0.81 & 1.00 & 1.00 & 14 (+0/+0/+0) \\
H-like & 1 & $10^{-4}$ &  & 0.89 & 1.23 & 1.21 & 2.88 & 3.00 & 2.99 & 0.78 & 0.88 & 0.88 & 11 (+0/+0/+0) \\
H-like & 1 & $10^{-5}$ &  & 0.87 & 1.14 & 1.13 & 2.46 & 2.31 & 2.31 & 0.77 & 0.84 & 0.84 & 14 (+0/+0/+0) \\
H-like & 1 & $10^{-6}$ &  & 0.90 & 1.24 & 1.23 & 2.19 & 1.94 & 1.94 & 0.77 & 0.72 & 0.72 & 16 (+0/+0/+0) \\
H-like & 10 & $10^{-3}$ &  & 0.89 & 1.18 & 1.18 & 3.06 & 3.21 & 3.21 & 0.77 & 0.72 & 0.72 & 11 (+0/+0/+0) \\
H-like & 10 & $10^{-4}$ &  & 0.86 & 1.14 & 1.13 & 2.75 & 2.67 & 2.67 & 0.77 & 0.73 & 0.73 & 11 (+0/+0/+0) \\
H-like & 10 & $10^{-5}$ &  & 0.86 & 1.11 & 1.10 & 2.40 & 2.21 & 2.21 & 0.76 & 0.73 & 0.73 & 13 (+0/+0/+0) \\
H-like & 18 & $10^{-3}$ &  & 0.88 & 1.16 & 1.15 & 3.15 & 3.14 & 3.14 & 0.75 & 0.75 & 0.75 & 11 (+0/+0/+0) \\
H-like & 18 & $10^{-4}$ &  & 0.87 & 1.13 & 1.11 & 2.66 & 2.63 & 2.63 & 0.77 & 0.73 & 0.73 & 11 (+0/+0/+0) \\
H-like & 18 & $10^{-5}$ & $^\dagger$ & 5.05 & 6.47 & 6.45 & 7.61 & 7.11 & 7.11 & 0.76 & 0.73 & 0.73 & 13 (+0/+0/+0) \\
H-like & 36 & $10^{-3}$ &  & 0.86 & 1.20 & 1.21 & 2.98 & 3.04 & 3.04 & 0.77 & 0.73 & 0.73 & 9 (+0/-1/-1) \\
H-like & 36 & $10^{-4}$ &  & 0.87 & 1.13 & 1.12 & 2.68 & 2.52 & 2.52 & 0.75 & 0.75 & 0.75 & 11 (+0/+0/+0) \\
H-like & 36 & $10^{-5}$ &  & 0.87 & 1.14 & 1.14 & 2.63 & 2.67 & 2.67 & 0.74 & 0.77 & 0.77 & 14 (+0/+0/+0) \\
H-like & 54 & $10^{-3}$ &  & 0.87 & 1.20 & 1.20 & 2.90 & 2.96 & 2.96 & 0.76 & 0.73 & 0.73 & 9 (+0/-1/-1) \\
H-like & 54 & $10^{-4}$ &  & 0.96 & 1.12 & 1.11 & 2.91 & 2.77 & 2.77 & 0.72 & 0.75 & 0.75 & 12 (-1/+0/+0) \\
H-like & 54 & $10^{-5}$ & $^\dagger$ & 13.38 & 17.71 & 17.62 & 6.92 & 7.00 & 7.00 & 2.64 & 2.73 & 2.73 & 14 (+0/+0/+0) \\
H-like & 80 & $10^{-3}$ &  & 0.75 & 0.83 & 0.81 & 3.07 & 3.02 & 3.02 & 0.75 & 0.75 & 0.75 & 12 (+2/+4/+4) \\
H-like & 80 & $10^{-4}$ &  & 0.87 & 1.11 & 1.10 & 3.19 & 3.15 & 3.15 & 0.74 & 0.77 & 0.77 & 14 (+0/+0/+0) \\
H-like & 80 & $10^{-5}$ &  & 0.79 & 1.16 & 1.16 & 2.29 & 2.30 & 2.30 & 0.79 & 1.00 & 1.00 & 16 (+2/+0/+0) \\
He-like & 2 & $10^{-3}$ &  & 1.57 & 2.15 & 2.17 & 2.02 & 2.00 & 1.99 & 1.28 & 1.48 & 1.48 & 10 (+0/+0/+0) \\
He-like & 2 & $10^{-4}$ &  & 0.92 & 1.25 & 1.24 & 2.77 & 2.82 & 2.82 & 0.78 & 0.85 & 0.85 & 14 (+0/+0/+0) \\
He-like & 2 & $10^{-5}$ &  & 0.90 & 1.20 & 1.20 & 2.30 & 2.26 & 2.26 & 0.77 & 0.82 & 0.82 & 16 (+0/+0/+0) \\
He-like & 10 & $10^{-3}$ &  & 0.93 & 1.32 & 1.31 & 2.96 & 3.05 & 3.05 & 0.77 & 0.72 & 0.72 & 13 (+0/-1/-1) \\
He-like & 10 & $10^{-4}$ &  & 0.90 & 1.17 & 1.16 & 2.91 & 2.94 & 2.94 & 0.77 & 0.73 & 0.73 & 16 (+0/+0/+0) \\
He-like & 10 & $10^{-5}$ & $^\dagger$ & 5.60 & 7.16 & 7.10 & 5.43 & 5.15 & 5.15 & 2.67 & 2.55 & 2.55 & 19 (+0/+0/+0) \\
He-like & 18 & $10^{-3}$ &  & 0.91 & 1.18 & 1.16 & 2.99 & 3.16 & 3.16 & 0.75 & 0.75 & 0.75 & 11 (+0/+0/+0) \\
He-like & 18 & $10^{-4}$ &  & 0.90 & 1.16 & 1.14 & 2.88 & 2.99 & 2.99 & 0.77 & 0.73 & 0.73 & 15 (+0/+0/+0) \\
He-like & 18 & $10^{-5}$ & $^\dagger$ & 2.88 & 3.65 & 3.65 & 6.92 & 6.68 & 6.68 & 0.76 & 0.73 & 0.73 & 19 (+0/+0/+0) \\
He-like & 36 & $10^{-3}$ &  & 0.91 & 1.22 & 1.21 & 3.04 & 3.13 & 3.12 & 0.77 & 0.73 & 0.73 & 12 (+0/-1/-1) \\
He-like & 36 & $10^{-4}$ &  & 0.90 & 1.15 & 1.13 & 2.89 & 2.80 & 2.80 & 0.75 & 0.75 & 0.75 & 15 (+0/+0/+0) \\
He-like & 36 & $10^{-5}$ & $^\dagger$ & 1.67 & 2.14 & 2.14 & 6.09 & 6.42 & 6.42 & 0.74 & 0.77 & 0.77 & 18 (+0/+0/+0) \\
He-like & 54 & $10^{-3}$ &  & 0.90 & 0.94 & 0.93 & 3.29 & 3.50 & 3.50 & 0.76 & 0.73 & 0.73 & 12 (+0/+2/+2) \\
He-like & 54 & $10^{-4}$ &  & 0.90 & 1.13 & 1.12 & 3.04 & 2.97 & 2.98 & 0.72 & 0.75 & 0.75 & 14 (+0/+0/+0) \\
He-like & 54 & $10^{-5}$ & $^\dagger$ & 12.62 & 16.22 & 16.27 & 5.93 & 6.36 & 6.36 & 2.62 & 2.72 & 2.72 & 18 (+0/+0/+0) \\
He-like & 80 & $10^{-3}$ &  & 0.91 & 1.11 & 1.09 & 3.14 & 3.17 & 3.18 & 0.74 & 0.71 & 0.71 & 13 (+0/+0/+0) \\
He-like & 80 & $10^{-4}$ &  & 0.90 & 1.12 & 1.11 & 3.07 & 3.15 & 3.15 & 0.74 & 0.77 & 0.77 & 15 (+0/+0/+0) \\
He-like & 80 & $10^{-5}$ &  & 0.93 & 1.19 & 1.19 & 2.06 & 2.24 & 2.24 & 0.79 & 1.00 & 1.00 & 18 (+0/+0/+0) \\
Be-like & 4 & $10^{-4}$ & $^\dagger$ & 1.74 & 2.29 & 2.29 & 2.95 & 2.89 & 2.88 & 0.78 & 0.84 & 0.84 & 15 (+0/+0/+0) \\
Be-like & 10 & $10^{-3}$ & $^\dagger$ & 1.73 & 2.18 & 2.17 & 3.02 & 2.82 & 2.82 & 2.04 & 1.96 & 1.96 & 16 (+0/+0/+0) \\
Be-like & 10 & $10^{-4}$ & $^\dagger$ & 1.71 & 2.14 & 2.15 & 2.72 & 2.66 & 2.67 & 0.77 & 0.77 & 0.77 & 18 (+0/+0/+0) \\
Be-like & 10 & $10^{-5}$ &  & 1.69 & 2.12 & 2.11 & 1.96 & 1.75 & 1.75 & 0.77 & 0.73 & 0.73 & 22 (+0/+0/+0) \\
Be-like & 36 & $10^{-3}$ &  & 1.51 & 1.66 & 1.65 & 2.36 & 2.20 & 2.20 & 0.77 & 0.73 & 0.73 & 13 (+0/+1/+1) \\
Be-like & 36 & $10^{-4}$ &  & 3.13 & 3.78 & 3.79 & 3.63 & 3.28 & 3.29 & 0.76 & 0.74 & 0.74 & 18 (+0/+0/+0) \\
Be-like & 36 & $10^{-5}$ & $^\dagger$ & 2.88 & 3.56 & 3.56 & 3.38 & 3.17 & 3.19 & 0.75 & 0.76 & 0.76 & 23 (+0/+0/+0) \\
Be-like & 80 & $10^{-3}$ &  & -- & 3.15 & 3.16 & -- & 2.52 & 2.51 & -- & 0.73 & 0.73 & 24 (--/-10/-10) \\
Be-like & 80 & $10^{-4}$ &  & 3.55 & 4.26 & 4.23 & 3.71 & 3.21 & 3.22 & 0.75 & 0.76 & 0.76 & 16 (+0/+0/+0) \\
Be-like & 80 & $10^{-5}$ & $^\dagger$ & 3.94 & 4.84 & 4.81 & 4.74 & 4.68 & 4.68 & 0.77 & 0.89 & 0.89 & 21 (+0/+0/+0) \\
LiH & 3 & $10^{-3}$ &  & 1.39 & 1.89 & 1.88 & 1.61 & 1.57 & 1.56 & 1.26 & 1.42 & 1.42 & 28 (+0/+0/+0) \\
LiH & 3 & $10^{-4}$ &  & 1.31 & 1.77 & 1.77 & 1.66 & 1.57 & 1.58 & 1.53 & 1.78 & 1.78 & 27 (+0/+0/+0) \\
LiH & 3 & $10^{-5}$ & $^\dagger$ & 1.25 & 1.71 & 1.72 & 1.45 & 1.37 & 1.41 & 1.53 & 1.68 & 1.68 & 32 (+1/+0/+0) \\
HgH$^{77+}$ & 80 & $10^{-3}$ &  & -- & 1.85 & 1.85 & -- & 2.53 & 2.53 & -- & 0.73 & 0.73 & 16 (--/-2/-2) \\
HgH$^{77+}$ & 80 & $10^{-4}$ & $^\dagger$ & 3.32 & 4.54 & 4.50 & 3.38 & 2.94 & 2.93 & 2.15 & 2.19 & 2.19 & 19 (-3/-5/-5) \\
HgH$^{77+}$ & 80 & $10^{-5}$ & $^\dagger$ & 9.30 & 11.38 & 11.51 & 3.68 & 3.64 & 3.62 & 2.34 & 2.70 & 2.70 & 20 (+0/+0/+0) \\
\end{longtable}

\endgroup

\subsection*{Operations and signed permutations}

\begin{table}[!htbp]
    \caption{Pointwise cost of the tree operations for the eight-channel multivector, in real multiplications per grid point relative to a full geometric product. Signed permutations involve sign changes and additions only.}
    \label{tab:si_relops}
    \centering
    \small
    \setlength{\tabcolsep}{4pt}
    \begin{tabular}{llc}
\toprule
operation & output & \begin{tabular}[b]{@{}c@{}}cost relative to\\the full product\end{tabular} \\
\midrule
full geometric product $XY$ & 8 channels & $1$ \\
real tree times multivector & 8 channels & $1/8$ \\
dot density $g(X,Y)$ & real & $1/8$ \\
pair density & 4 channels & $1/2$ \\
module product & 8 channels & $1/2$ \\
covariants, first set of eight & 8 densities & $0.69$ \\
covariants, second set of eight & 8 densities & $0.56$ \\
sum of permuted trees (signed permutations) & 8 channels & $0$ \\
\bottomrule
\end{tabular}

\end{table}

\noindent
The tables below give the signed permutations of the eight channels for the Dirac generators in 1H and 1B.
Blades are written with lower indices, $\gamma_0=\gamma^0$ and $\gamma_k=-\gamma^k$, so that $\gamma_{0k}=\gamma^{k0}$, $\gamma_{jk}=\gamma^{jk}$ and $\gamma_{0123}=-\gamma^{0123}$.
The entry below a blade of the header is the blade, with its sign, to which the coefficient of that channel is sent.
The real matrices representing $I$ and $\hat{\mathcal T}$ are orthogonal and skew-symmetric. Those representing $\beta_{\mathrm D}$ and the three $\alpha_k$ are orthogonal and symmetric. We checked their squares, the Dirac anticommutation relations, the commutation of $I$ with the Dirac Hamiltonian generators and the antilinearity of time reversal.

For 1B the blade dictionary in these tables is $\mathbf i=\gamma_{23}$, $\mathbf j=-\gamma_{13}$, $\mathbf k=\gamma_{12}$ and $I=\gamma_{0123}$. With this choice the tabulated partner has the opposite overall sign to Eq.~\eqref{eq:biquaternion_time_reversal}. Changing the phase of the partner changes both its amplitude and the corresponding overlap in Eq.~\eqref{eq:pair_exchange}, leaving the exchange contribution unchanged.

\begin{table}[!htbp]
    \caption{Signed permutation of the eight channels for each generator in 1H.}
    \label{tab:si_perm_h}
    \centering
    \scriptsize
    \setlength{\tabcolsep}{3pt}
    \begin{tabular}{lcccccccc}
\toprule
map & $1$ & $\gamma_{01}$ & $\gamma_{02}$ & $\gamma_{03}$ & $\gamma_{12}$ & $\gamma_{13}$ & $\gamma_{23}$ & $\gamma_{0123}$ \\
\midrule
$I$ & $-\gamma_{12}$ & $+\gamma_{02}$ & $-\gamma_{01}$ & $-\gamma_{0123}$ & $+1$ & $+\gamma_{23}$ & $-\gamma_{13}$ & $+\gamma_{03}$ \\
$\beta$ & $+1$ & $-\gamma_{01}$ & $-\gamma_{02}$ & $-\gamma_{03}$ & $+\gamma_{12}$ & $+\gamma_{13}$ & $+\gamma_{23}$ & $-\gamma_{0123}$ \\
$\alpha_1$ & $+\gamma_{01}$ & $+1$ & $-\gamma_{12}$ & $-\gamma_{13}$ & $-\gamma_{02}$ & $-\gamma_{03}$ & $+\gamma_{0123}$ & $+\gamma_{23}$ \\
$\alpha_2$ & $+\gamma_{02}$ & $+\gamma_{12}$ & $+1$ & $-\gamma_{23}$ & $+\gamma_{01}$ & $-\gamma_{0123}$ & $-\gamma_{03}$ & $-\gamma_{13}$ \\
$\alpha_3$ & $+\gamma_{03}$ & $+\gamma_{13}$ & $+\gamma_{23}$ & $+1$ & $+\gamma_{0123}$ & $+\gamma_{01}$ & $+\gamma_{02}$ & $+\gamma_{12}$ \\
$\hat{\mathcal T}$ & $+\gamma_{13}$ & $+\gamma_{03}$ & $+\gamma_{0123}$ & $-\gamma_{01}$ & $+\gamma_{23}$ & $-1$ & $-\gamma_{12}$ & $-\gamma_{02}$ \\
\bottomrule
\end{tabular}

\end{table}

\begin{table}[!htbp]
    \caption{As Table~\ref{tab:si_perm_h} for 1B. The time-reversal row uses the same channel convention as in 1H.}
    \label{tab:si_perm_b}
    \centering
    \scriptsize
    \setlength{\tabcolsep}{3pt}
    \begin{tabular}{lcccccccc}
\toprule
map & $1$ & $\gamma_{01}$ & $\gamma_{02}$ & $\gamma_{03}$ & $\gamma_{12}$ & $\gamma_{13}$ & $\gamma_{23}$ & $\gamma_{0123}$ \\
\midrule
central unit $I$ & $+\gamma_{0123}$ & $+\gamma_{23}$ & $-\gamma_{13}$ & $+\gamma_{12}$ & $-\gamma_{03}$ & $+\gamma_{02}$ & $-\gamma_{01}$ & $-1$ \\
$\beta$ & $-\gamma_{03}$ & $+\gamma_{13}$ & $+\gamma_{23}$ & $-1$ & $-\gamma_{0123}$ & $+\gamma_{01}$ & $+\gamma_{02}$ & $-\gamma_{12}$ \\
$\alpha_1$ & $+1$ & $+\gamma_{01}$ & $-\gamma_{02}$ & $-\gamma_{03}$ & $-\gamma_{12}$ & $-\gamma_{13}$ & $+\gamma_{23}$ & $+\gamma_{0123}$ \\
$\alpha_2$ & $+\gamma_{12}$ & $+\gamma_{02}$ & $+\gamma_{01}$ & $-\gamma_{0123}$ & $+1$ & $-\gamma_{23}$ & $-\gamma_{13}$ & $-\gamma_{03}$ \\
$\alpha_3$ & $+\gamma_{13}$ & $+\gamma_{03}$ & $+\gamma_{0123}$ & $+\gamma_{01}$ & $+\gamma_{23}$ & $+1$ & $+\gamma_{12}$ & $+\gamma_{02}$ \\
$\hat{\mathcal T}$ & $+\gamma_{13}$ & $+\gamma_{03}$ & $+\gamma_{0123}$ & $-\gamma_{01}$ & $+\gamma_{23}$ & $-1$ & $-\gamma_{12}$ & $-\gamma_{02}$ \\
\bottomrule
\end{tabular}

\end{table}

\subsection*{Unit tests}

\noindent
The unit tests of the multivector layer cover the following.
\begingroup\renewcommand{\labelenumi}{(\roman{enumi})}
\begin{enumerate}
    \item Blade products and closure of the algebra against explicit Dirac matrices.
    \item Projection, evaluation and norm of multivector trees and the product of a real tree with a multivector tree.
    \item Time reversal and charge conjugation as signed permutations.
    \item The Dirac generators, overlap, Kramers identities, pair density and exchange in 1H and 1B, and the equality of the two on identical analytic spinors.
    \item The expanded Gram matrix, the L\"owdin orthonormalisation and the canonicalisation.
    \item The free Dirac operator against its pointwise form.
    \item The sixteen covariant forms against explicit $4\times4$ matrix elements.
    \item Currents, spin--orbit coupling, gauge covariance and rotor covariance of hydrogenic spinors.
\end{enumerate}
\endgroup

\subsection*{Bilinear covariants}

\paragraph{Choice of representative and sampling.}
The freedom to mix two degenerate Kramers partners must be fixed before comparing their local spin densities. We choose the representative with $\langle\hat j_z\rangle=+1/2$ in each pair. For the molecules the heavier nucleus is at the origin and the proton on the positive $z$ axis. The converged MW5 orbitals were sampled through their covariants on the $xz$ and $xy$ planes and on a three-dimensional grid. For the angle, small-component fraction, $K^0$ and Fierz residuals we exclude points with $J^0<10^{-4}J^0_{\max}$. The partner gives the same $s$ and opposite $\mathbf J$, $\mathbf K$ and $p$. The largest residual in the pair sums of $\mathbf J$ and $\mathbf K$ is of order $10^{-14}J^0_{\max}$ for LiH and $1.4\times10^{-9}J^0_{\max}$ for HgH$^{77+}$.

\paragraph{One tree for eight bilinears.}
Let $\mathcal I=\gamma^{0123}$ be the spacetime pseudoscalar. Using the space--time split with spatial basis $\gamma_k\gamma_0$, the eight entries can be assembled in the even multivector
\begin{equation}
    \Pi=s+\mathbf J+\mathcal I\mathbf K+\mathcal I p.
\end{equation}
The output is stored in the same tree type as the input spinor (see the scheme in Fig.~\ref{fig:covmap} of the main text). Its grid can refine further, since the bilinears are quadratic in the orbital. For LiH and HgH$^{77+}$ the two output trees together have, respectively, about 1.2 and 3.3 times as many nodes as the two orbital trees. The mapping was not included in the SCF timings.

For $J^0>0$ the time components follow from
\begin{equation}
    J^0=\sqrt{s^2+p^2+|\mathbf J|^2},\qquad
    K^0=\frac{\mathbf J\cdot\mathbf K}{J^0}.
\end{equation}
At regular points the tensor is $S=(p-s\mathcal I)(J\wedge K)/(s^2+p^2)$. The identities used to reconstruct $J^0$ and $K^0$ are then satisfied by construction. An independent residual for this tree is $K^2+s^2+p^2$.

For comparison, we also project all sixteen bilinears directly in two groups of eight. The first contains $J^0$, $\mathbf J$, $s$ and $\mathbf K$, and the second contains $K^0$, $p$ and the six tensor components. The operation counts in Table~\ref{tab:si_relops} refer to these two groups. Comparing the shared entries with those from $\Pi$ gives differences of up to $5\times10^{-5}J^0_{\max}$ for HgH$^{77+}$ and coincident values on the common LiH grid. With the \emph{independently projected} $J^0$, the median of $|J^2-s^2-p^2|/(J^0)^2$ is about $4\times10^{-10}$ for LiH and $10^{-6}$ for HgH$^{77+}$. These residuals probe the consistency of the projected fields. Any spinor, converged or otherwise, obeys the underlying algebraic identities pointwise.

\paragraph{Current and spin along the bond.}
For a stationary state in a local electrostatic potential, the Gordon decomposition~\cite{Gordon1928} in atomic units gives
\begin{equation}
    c\mathbf J=\mathbf j_{\mathrm{conv}}
       +\tfrac12\nabla\times(\Psi_D^\dagger\beta_{\mathrm D}
       \boldsymbol\Sigma\Psi_D),
    \label{eq:si_gordon}
\end{equation}
where $\mathbf j_{\mathrm{conv}}$ is the convective contribution and $\boldsymbol\Sigma$ contains the Pauli matrices in each diagonal block. For a real non-relativistic $\sigma$ orbital the convective contribution vanishes. Neglecting terms quadratic in the small component gives $c\mathbf J\simeq\frac12\nabla\times\mathbf K$. For our molecular Dirac--Fock orbitals, which include nonlocal exchange, we test this approximation numerically.

In the LiH valence orbital the tilt of $\mathbf K$ from the bond is below $0.2^\circ$ where $J^0>10^{-3}J^0_{\max}$. Along the two lines in Fig.~\ref{fig:bond}, the normalised azimuthal current and the spin curl divided by $2cJ^0$ differ by at most $3\times10^{-4}$ and $9\times10^{-5}$ in this region. We use $r_\perp$ for the cylindrical radius, denoted by $\rho$ in the two bond figures. The local rapidity of the current direction at regular points is $\eta=\operatorname{artanh}(|\mathbf J|/J^0)$.

\begin{figure*}[tbp]
    \centering
    \includegraphics{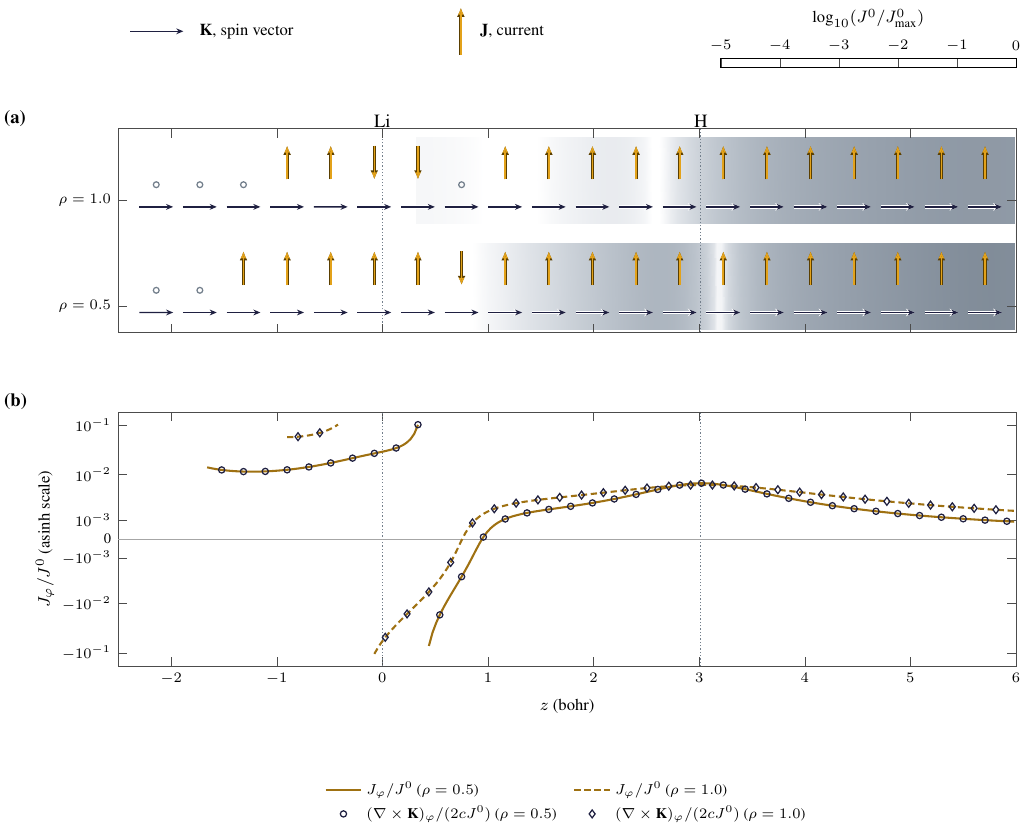}
    \caption{Local spin frame along the bond of LiH (valence orbital, Kramers representative with $\langle\hat j_z\rangle=+1/2$, Li at $z=0$, H at $z=3.015$~bohr). (a) On two lines parallel to the bond, at $\rho=0.5$ and $1.0$~bohr from it, each sample carries the unit spin vector $\mathbf K/|\mathbf K|$ (ink arrow, filled head) and the unit current $\mathbf J/|\mathbf J|$ (gold arrow, open head; up is counter-clockwise about the bond), drawn in the plane tangent to the cylinder $\rho=\mathrm{const}$. Circles: samples where the direction of $\mathbf J$ is not defined. Background: $\log_{10}(J^0/J^0_{\max})$. (b) $J_\varphi/J^0=v_\varphi/c$ (gold lines) and $(\nabla\times\mathbf K)_\varphi/(2cJ^0)$ from central differences of the sampled $\mathbf K$ (ink markers) on the two lines, on an asinh scale.}
    \label{fig:bond}
\end{figure*}

For HgH$^{77+}$ we examine the same quantities much closer to the heavy nucleus (Fig.~\ref{fig:bondhg}). For Hg $1s$, $K_z/|\mathbf K|>0.995$ along both lines. For Hg $2s$ at $r_\perp=0.020$~bohr, the spin points against the quantisation axis near $z=0$. The arrows omit the radial component of the spin density, which can tilt the full vector by up to $53^\circ$ out of the plane shown. Equation~\eqref{eq:cov_Ktexture}, evaluated with the molecular $s$ and $J^0$, reproduces the sampled $\mathbf K$ to within $10^{-2}J^0$ for points within 0.08~bohr of Hg with $J^0>10^{-3}J^0_{\max}$. This is a test of the central-field approximation in the molecular core.

\begin{figure*}[tbp]
    \centering
    \includegraphics{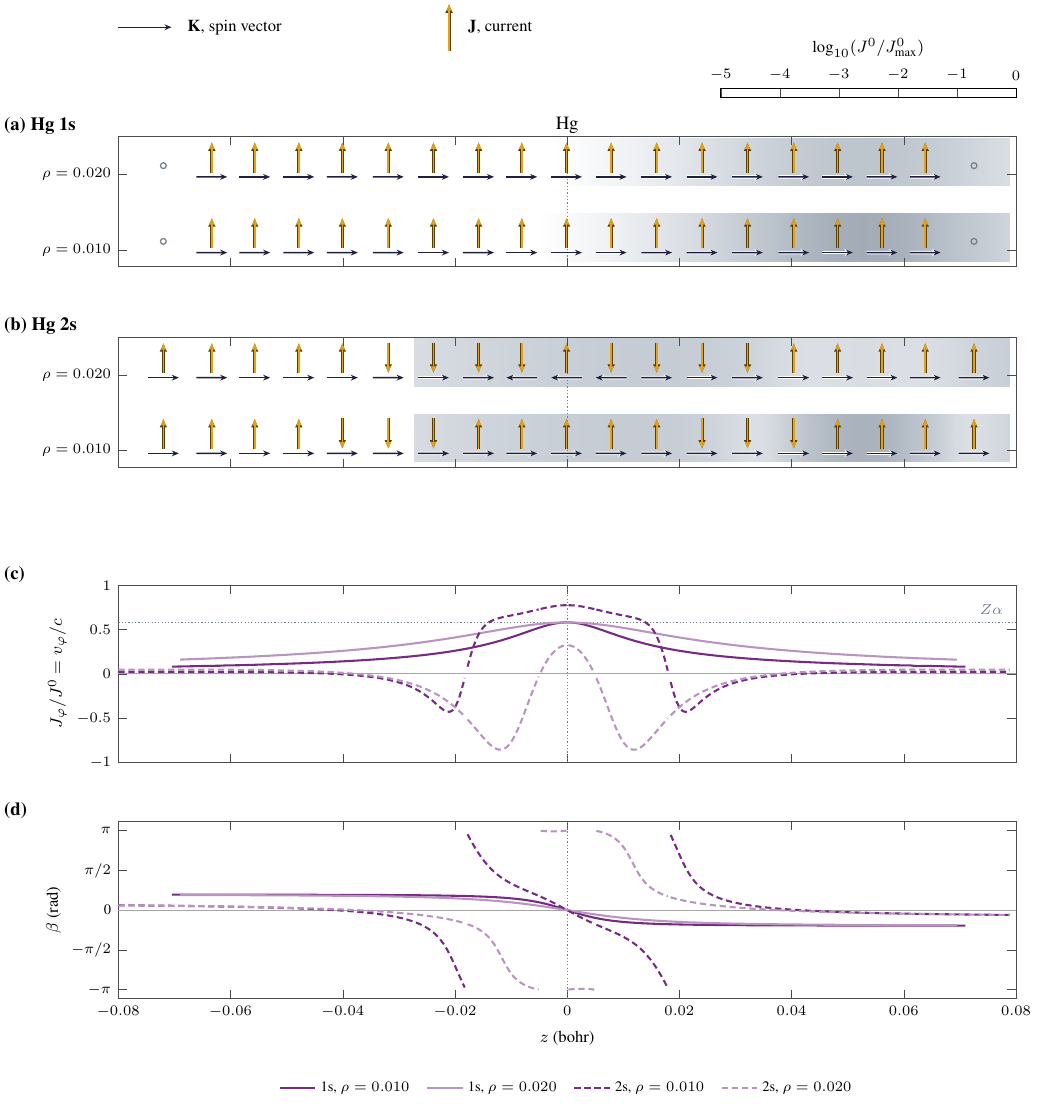}
    \caption{Same construction as Fig.~\ref{fig:bond} for HgH$^{77+}$ along the bond (Hg at $z=0$), on two lines at $\rho=0.010$ and $0.020$~bohr. (a) Hg 1s, (b) Hg 2s: unit spin vector $\mathbf K/|\mathbf K|$ (ink arrows) and unit current $\mathbf J/|\mathbf J|$ (gold arrows), all of the same length; $\mathbf K$ is shown without its radial part. Circles: no direction defined. (c) $J_\varphi/J^0=v_\varphi/c$ and (d) Yvon--Takabayasi angle $\beta$ along the two lines (solid: 1s, dashed: 2s; dark: $\rho=0.010$, light: $\rho=0.020$~bohr); dotted: $Z\alpha=0.584$.}
    \label{fig:bondhg}
\end{figure*}

\paragraph{Hydrogenic reference and the Fierz sphere.}
For a point nucleus set $\lambda=\sqrt{1-(Z\alpha)^2}$. For the $1s$ state, up to the sign convention for $p$, the coordinates in Eq.~\eqref{eq:fierz_sphere} are
\begin{equation}
   (s,p,|\mathbf J|)/J^0=(\lambda,\ \pm Z\alpha\cos\vartheta,\ Z\alpha\sin\vartheta).
\end{equation}
Hence the small-component fraction is $(1-\lambda)/2$, the on-axis value of $|\beta|$ is $\arcsin(Z\alpha)$ and the equatorial value of $|\mathbf J|/J^0$ is $Z\alpha$. For Hg these values are 0.094, 0.623~rad and 0.584, respectively. In HgH$^{77+}$ we find approximately 0.093, 0.62~rad and 0.582 for the core orbital outside the nuclear region. For a Gaussian nucleus the small component of the central $1s$ solution goes to zero at the centre. The departure from the point-nucleus result is visible in Fig.~\ref{fig:cov}f.

The transverse radius on the sphere is $R(\mathbf r)=\sqrt{p^2+|\mathbf J|^2}/J^0$. In Fig.~\ref{fig:sigma} we summarise the sampled $1s$ radii through $\sigma=Z-\operatorname{median}(R)/\alpha$. For a point-nucleus hydrogenic $1s$ state this quantity is identically zero. With our Gaussian nuclei its magnitude is at most 0.006 up to $Z=54$ and 0.047 for $Z=80$. The corresponding values for the He- and Be-like ions are about 0.32--0.37, with 0.35 for Li $1s$ and 0.33 for Hg $1s$ in the two molecules. This empirical measure of departure from the hydrogenic radius can depend on the sampling of the orbital. We have not established a grid-independent screening constant.

\begin{figure}[tbp]
    \centering
    \includegraphics[width=0.6\linewidth,keepaspectratio]{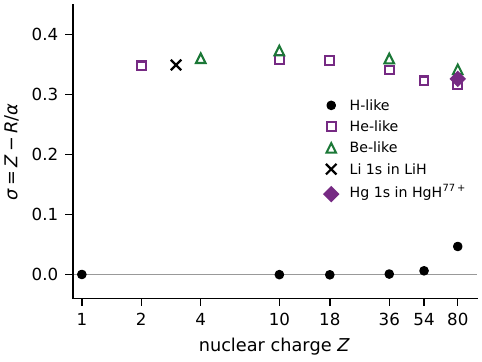}
    \caption{The descriptor $\sigma=Z-R/\alpha$ for the $1s$ orbitals of the H-, He- and Be-like ions and for Li and Hg in the two molecules, where $R$ is the median transverse radius on the Fierz sphere. It vanishes for a point-nucleus hydrogenic $1s$ state.}
    \label{fig:sigma}
\end{figure}

\begin{figure}[tbp]
    \centering
    \includegraphics[width=0.8\linewidth,height=0.55\textheight,keepaspectratio]{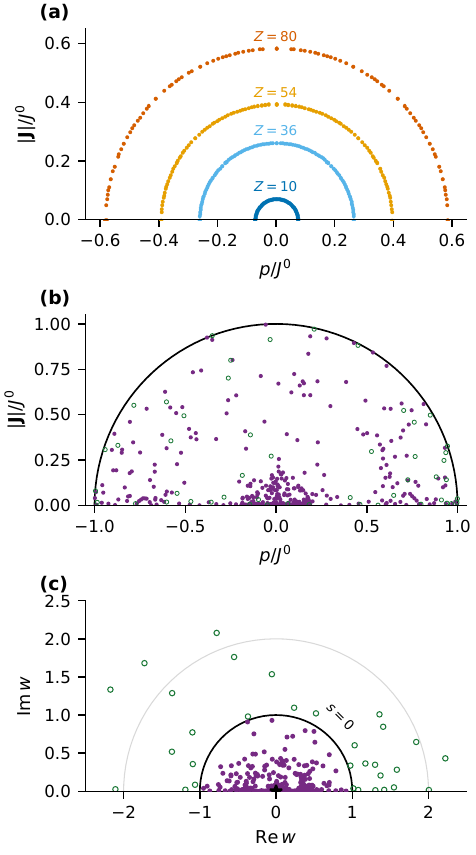}
    \caption{(a) Orthogonal projection onto the $(p,|\mathbf J|)/J^0$ plane for H-like $1s$ orbitals. (b) The corresponding Hg $2s$-like orbital of HgH$^{77+}$, with opposite signs of $s$ distinguished by colour and symbol. The boundary of the half disc is $s=0$ along its circular arc. (c) Stereographic image of the same samples. Points with $s<0$ lie outside the unit circle. Of 420 points, 19 have $|w|>2.5$ and fall outside the window.}
    \label{fig:flat}
\end{figure}

\begin{figure}[tbp]
    \centering
    \includegraphics[width=\linewidth,height=0.55\textheight,keepaspectratio]{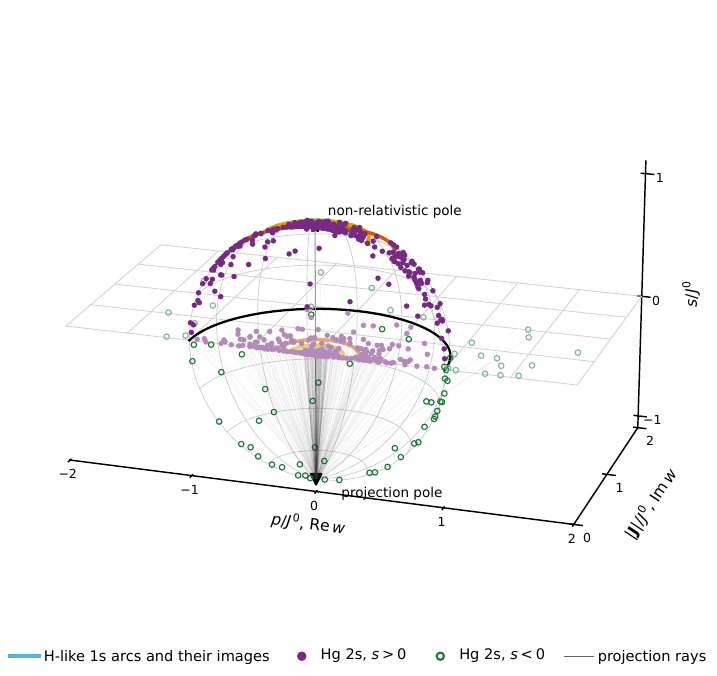}
    \caption{Projection of the normalised sphere from $s/J^0=-1$ onto $s=0$. The rays connect each sample to its stereographic image, drawn in a lighter shade. The $1s$ arcs become concentric semicircles. The Hg $2s$-like samples reach both sides of $|w|=1$. Images with $|w|>2$ are omitted.}
    \label{fig:stereo}
\end{figure}

\paragraph{An integral of the current.}
For a representative with $m_j=+1/2$ we define the orbital magnetic moment about the chosen origin by $\mu_z=-\frac12\int(\mathbf r\times c\mathbf J)_z\,\mathrm d^3r$. With $\mu_{\mathrm B}=1/2$ in atomic units, $\mu_z=-g_J m_j\mu_{\mathrm B}$ gives
\begin{equation}
    g_J=2\int(\mathbf r\times c\mathbf J)_z\,\mathrm d^3r,\qquad
    g_s=\frac23\left(1+2\int s\,\mathrm d^3r\right).
\end{equation}
The second expression follows for an $s_{1/2}$ state in a local central electrostatic potential~\cite{Breit1928,Karshenboim2005}. For a point Coulomb field $\int s\,\mathrm d^3r$ equals $\lambda$ for $1s$ and $\sqrt{(1+\lambda)/2}$ for $2s$. For the molecular and many-electron orbitals the comparison is diagnostic, since the molecular potential is not central and exchange is nonlocal. The quantities refer to a selected representative, not to the magnetic response of a closed shell.

For the sampled orbitals $g_J$ and $g_s$ agree to within $9\times10^{-5}$ (Fig.~\ref{fig:g}). The one-electron result at $Z=80$ differs from the point-nucleus result by about $4\times10^{-4}$. For the many-electron cases the differences reach $3\times10^{-3}$. The comparison alone does not separate the effects of finite nuclear size, the other electrons and the numerical integration. The additional calculations at ten times the physical speed of light are included only in this figure.

\begin{figure}[tbp]
    \centering
    \includegraphics{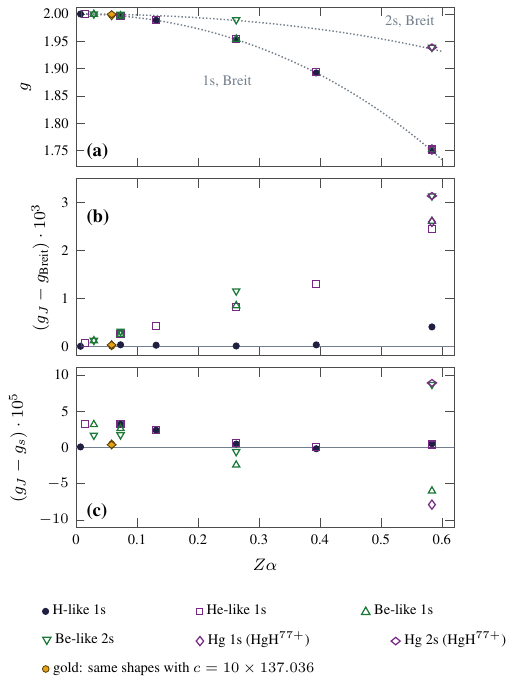}
    \caption{Orbital magnetic diagnostics of the Kramers representatives from the packed covariants, against $Z\alpha$ ($\alpha=1/c$) for the $s_{1/2}$ orbitals of the H-like, He-like and Be-like ions and the Hg orbitals of HgH$^{77+}$. (a) $g_J=2\int(\mathbf r\times c\mathbf J)_z\,\mathrm d^3r$ from the current slots; dotted: Breit's point-nucleus values for 1s and 2s. (b) $g_J$ minus Breit's value, in units of $10^{-3}$. (c) $g_J-g_s$ in units of $10^{-5}$, with $g_s$ from the scalar slot. Gold: additional calculations with $c=10\times137.036$.}
    \label{fig:g}
\end{figure}

\endgroup

\end{document}